\documentclass[11pt]{article}
\usepackage{xcolor}

\usepackage{soul}

\usepackage[a4paper,margin=1in]{geometry}

\usepackage{lipsum}
\usepackage{amsmath,amsfonts,amsthm}
\usepackage{algorithmic}
\usepackage{algorithm}
\usepackage{array}
\usepackage[caption=false,font=normalsize,labelfont=sf,textfont=sf]{subfig}
\usepackage{textcomp}
\usepackage{stfloats}
\usepackage{url}
\usepackage{verbatim}
\usepackage{graphicx}
\usepackage{cite}
\usepackage{mwe} 

\title{Testing the Thermodynamics of Order-Book Economies}

\author{
A. Padigala\thanks{Corresponding author: ashrita.padigala@student.manchester.ac.uk}\\
Department of Physics \& Astronomy, University of Manchester
\and
R. S. MacKay\\
Mathematics Institute, University of Warwick
}
\begin{document}

\maketitle

\newtheorem{theorem}{Theorem}
\newtheorem{lemma}{Lemma}

\begin{abstract}
Thermal macroeconomics (TM) applies the axiomatic structure of classical thermodynamics to exchange economies, predicting that each economy admits an entropy function of state that governs macroscopic behaviour under contact. Previous tests of the framework have focussed primarily on bilateral exchange models in which agents meet pairwise and the outcome of exchanges is chosen from a probability distribution based on utility functions for the agents.  We extend the study to order-book economies, where exchange is mediated through a centralised exchange using quoted prices and order-matching rather than pairwise redistribution. The resulting dynamics are not easy to analyse and it is not even clear that the axioms for thermal macroeconomics hold, so we test thermodynamic behaviour empirically. Using a measurement technique that is economically analogous to calorimetry, we show that intensive variables can be measured, and remarkably they yield an integrable entropy surface. On the other hand, under full contact of two order-book economies, where both money and goods may flow between books, cross-book trading is dominated by price arbitrage rather than wealth distribution, and the books converge to a common midprice rather than to maximum entropy. Nonetheless, under financial contact between two order-books using an affiliate-based settlement mechanism, the standard thermodynamic prediction of temperature equalisation is recovered. 

\end{abstract}


\section{Introduction}

The application of thermodynamic ideas to economic systems has a long history, famously shown in the literature on the kinetic theory of wealth from the early 2000s \cite{YakovenkoRosser2009,ChakrabartiBook2013, DragulescuYakovenko2000}. The motivating analogy behind econophysics is that macroscopic economic phenomena, particularly wealth and income distributions, may emerge from large populations of interacting agents in a manner that is analogous to the emergence of thermodynamic observables from microscopic interactions in many-particle systems. Whether this analogy admits a rigorous formulation, and whether it predicts behaviour observable in economic systems remains a question of ongoing interest in econophysics and complexity science. 

A recent line of work \cite{CM} has developed a realisation of this analogy, called thermal macroeconomics. Following the Lieb-Yngvason axiomatic treatment of classical thermodynamics \cite{LY}, this framework specifies a set of macroscopic axioms that a qualifying exchange economy must satisfy, and shows that such economies admit an entropy function of state. Differences in entropy govern the direction of trade flows when economies are placed in contact, in a manner predicted by the second law of thermodynamics. For a broad class of simulated exchange economies, the entropy function was shown in \cite{M26} to coincide with the logarithm of a partition function for the stationary distribution of pairwise, utility-weighted exchange. Empirical tests of the framework's predictions on simulated economies, both inside and outside this class, were carried out in \cite{LMC1}, and a calorimetric procedure for measuring entropy (thereby extending to cases where it cannot be computed analytically) was developed and tested in \cite{LMC2}. 

In real economies, some fraction of exchanges are achieved bilaterally.  In the financial world, these are known as ``over the counter'' (OTC) trades.  A much larger fraction, however, are achieved by centralised exchanges.
An example of a real financial exchange is a \textit{limit-order book} (LOB), where agents wishing to trade will submit orders to a centralised exchange, specifying the quantity they wish to buy or sell, and the price beyond which they will not trade. Orders that can be matched against existing orders will execute immediately at the best  available price, descending iteratively to the next best price if the quantity available did not complete the order; orders that cannot do so, or the remains of ones that were not completed, are stored in the book until matched, cancelled or expired. 

We find that the framework's thermodynamic structure largely survives the transition to order-book dynamics. Specifically,  macroscopic intensive variables can be measured (via a small Cobb-Douglas meter economy as in \cite{LMC1}), and are found to yield an approximately integrable entropy surface. There are limitations, however:~when two order-book economies are placed in contact, nett flow of money and goods is governed by midprice differences rather than entropy change.  On the other hand, for a manner of financial contact using affiliates, economies at different temperatures do exhibit thermodynamic equilibration.  
We suspect that the previous discrepancy is due to failure to reach equilibrium using purely price-mediated exchange, and could be mediated by inclusion of some OTC trading.

In conclusion, our study should be regarded as a first attempt to incorporate order-book exchanges into the thermal macroeconomic framework, but not the final answer.  There may be relevant features that we have left out of our modelling, such as over-the-counter trading, which might lead to a better fit with both reality and the thermal macroeconomic theory.

\section{Order-book modelling}

\subsection{General structure of order-books}

A limit-order book is a centralised mechanism through which agents submit orders to trade a good, such as company shares, for money. These orders are submitted to an exchange and matched against one another. Modern electronic financial markets are organised around order-books, and the description below captures the essential features common to most implementations. 

Agents can submit two types of orders. A limit-order specifies a side (buy or sell), a quantity and a price beyond which the agent is unwilling to trade. The price would specify either the maximum price for a buy-order (a {\em bid}), or a minimum price for a sell-order (an {\em ask}). A market-order specifies only a side and a quantity, leaving the price to be determined by the current state of the book.

\begin{figure}
    \centering
    \includegraphics[width=0.75\linewidth]{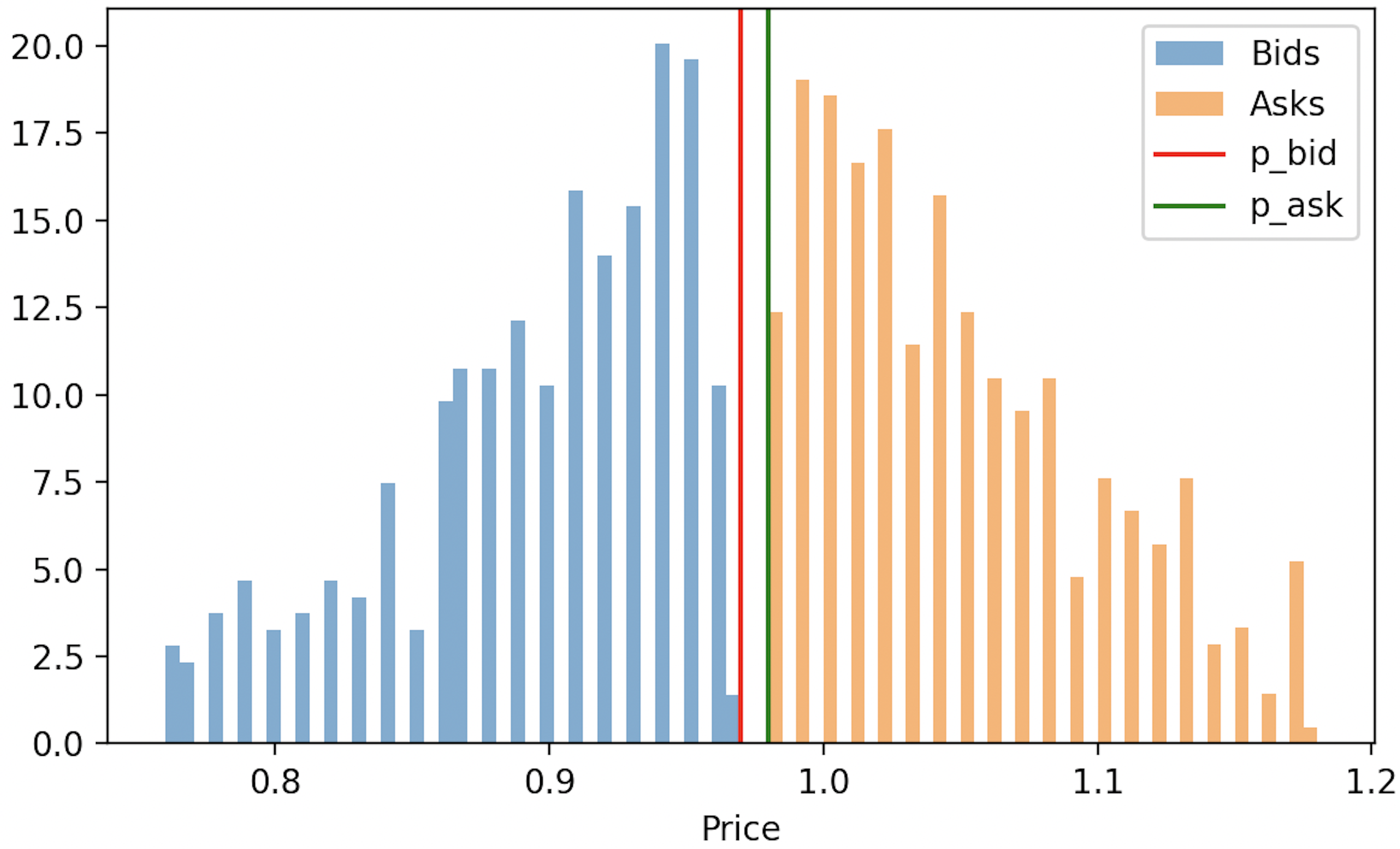}
    \caption{Histogram depicting the prices of the resting bids (blue) and asks (orange) of a simulated limit-order book economy. }
    \label{fig:order book state}
\end{figure}

The exchange maintains a list of all outstanding orders, sorted on each side by price. The highest outstanding bid price is called the best bid, denoted $p_{bid}$, and the lowest outstanding ask price is called the best ask, denoted $p_{ask}$. Since all orders that can be matched have already been processed, $p_{bid}<p_{ask}$.
The pair ($p_{bid}$, $p_{ask}$) is called the touch, and the difference, $s = p_{ask} - p_{bid}$ is called the spread. The average, $p_{mid} = \frac{p_{bid} + p_{ask}}{2}$ is called the midprice, and serves as a reference price for the good. The spread is always non-negative in a well-functioning book, meaning that if a bid price ever exceeds an ask price, the two orders are immediately matched. Refer to Figure \ref{fig:order book state} for a depiction of the state of an order book.

When a new order arrives, the exchange attempts to match it against the existing book. Orders in the book are called ``resting orders''.  A market bid executes immediately against the resting order at the best ask, paying $p_{ask}$ per unit. If the requested quantity exceeds the quantity available at $p_{ask}$, the remainder `walks the book' and executes against successive resting asks at higher prices until the requested quantity is filled. A market ask is matched symmetrically against resting bids, starting at $p_{bid}$. Each matched pair executes at the resting order's price. The resting order, having committed to its price earlier, retains price priority - this is the standard price-time priority rule used by most modern exchanges. 

A limit-order is first checked against the touch. A limit-bid at price $p < p_{ask}$ cannot match any existing ask, so it is added to the book and rests at price p. Similarly, a limit-ask at $p > p_{bid}$ is added to the book. These resting orders may be matched only later, when an incoming order on the opposite side crosses the touch and executes against them. 

A limit-order whose price crosses the touch (a bid at $p \geq p_{ask}$ or an ask at $p \leq p_{bid}$) is termed marketable, as it will execute immediately, just as a market-order would. In the model developed below, the agent action-sampling rule restricts limit-orders to prices strictly inside the book (bids below $p_{ask}$ and asks above $p_{bid}$), so marketable limit-orders do not arise. Immediate execution at the touch is instead captured by the market-order action type. 

The matching mechanics described above are deterministic, such that the resulting trades and resting orders are fully determined given the state of the book and an incoming order. The economic content of an order-book model lies entirely in the stochastic process by which agents generate orders over time, conditioned on their preferences, current holdings and the state of the book. Two broad modelling traditions address this question. The zero-intelligence tradition treats order arrivals as memoryless Poisson processes with prices drawn from a stationary distribution, and shows that many empirical regularities of real markets emerge from this minimal structure alone \cite{Smith2003, Daniels2003, Farmer2005}. Related rigorous queueing-theoretic treatments of Poisson-arrival order book models have been developed by \cite{KellyYudovina2018}, characterising scaling limits and stationary distributions of the book. The utility-driven tradition, in contrast, derives order-generation from agent preferences and strategic considerations \cite{ParlourSeppi2008}. The model we develop in the following sections sits between these two traditions. Agents' order-placement follows a noisy, utility-weighted rule rather than full strategic optimisation, to maintain consistency with the "noisy maximiser" framing of the thermal-macroeconomic framework of \cite{CM}. To allow agents to interact with a meter economy for entropy measurement, we have modelled the agents with utility functions, which also intrinsically allow agents to have a price for the good.

\subsection{Model setup}

We consider a limit-order book economy with money and just one sort of good, to keep things simple. We suppose agents have utility functions of the following ``Cobb-Douglas'' form:
\begin{equation}\label{eq:utility}
U(m,g) = m^{\eta-1}g^{\alpha-1}
\end{equation} 
for their amount \textit{m} of money, \textit{g} of goods and some $\eta, \alpha> 1$. We use the utility function firstly to reflect that agents have a price, depending on their current holdings, at which they would be indifferent to small trades. For the above utility function, the indifference price for an agent is
\begin{equation}
    p_{indiff} = \frac{\alpha-1}{\eta-1} \frac{m}{g},
\end{equation}
as will be explained in detail below. Secondly, the agents will use their utility functions to decide at what prices to place orders.

\subsubsection{Seeding stage}

To provide liquidity into the limit-order book, we allow for a very short 'seeding period', where agents post limit-orders for one unit of good at their indifference price.

The indifference price is the price for an exchange of money and goods at which an agent's utility does not change, to first order (i.e., the marginal utility of goods divided by the marginal utility of money). For Cobb-Douglas utility functions, this is derived from:

\begin{equation}\label{eq:marginal utility of money }
\frac{\partial U}{\partial m} = (\eta -1)\cdot m^{\eta-2}g^{\alpha-1},
\end{equation}

\begin{equation}\label{eq:marginal utility of goods }
\frac{\partial U}{\partial g} = (\alpha -1)\cdot m^{\eta-1}g^{\alpha-2},
\end{equation}
\begin{equation}\label{eq:implied price 2 }
p_{indiff}=\frac{\partial U}{\partial g}/\frac{\partial U}{\partial m}
\end{equation}
where $\frac{\partial U}{\partial m}$ and $\frac{\partial u}{\partial g}$ are the marginal utilities of money and goods respectively. In regimes where the order-book is thin or empty, agents use this indifference price to submit orders. 

Agents choose whether to submit a bid or ask by sampling from a Bernoulli distribution derived from their Cobb-Douglas preferences. Specifically, let

\begin{equation}\label{eq:r ratio}
r = \frac{\eta -1}{\alpha + \eta -2}.
\end{equation}
 
  A random variable $X\sim$ $U(0,1)$ is drawn, and the agent submits an ask if ${X < r}$, or a bid otherwise. The bid/ask probability uses the preference parameters ($\eta, \alpha$) to let agents decide whether to post a bid or an ask; the ratio $r$ represents the weight of their money preference normalised over the sum of both preferences. Agents with a higher $r$ have a higher preference towards money, so are more likely to post an ask. The purpose is merely to initialise trading behaviour with a simple, preference-consistent bias when providing initial liquidity into the book.

\subsubsection{Post-seeding stage}
\label{subsec:post-seeding}
After the seeding period, consider a set $\mathcal{A}$ of feasible actions the agents can carry out. Each action, $a$, within $\mathcal{A}$ is one of the following:
\begin{itemize}
\item market buy (a bid at $p_{ask}$),
\item market sell (an ask at $p_{bid}$),
\item limit bid at some \textit{$p < p_{ask}$}, or
\item limit ask at some \textit{$p > p_{bid}$}.
\end{itemize}
We initially suppose all orders are for a single unit of the good, to keep things simple. Additionally, we do not consider agents placing limit-orders that would execute immediately, as these can be equivalently achieved as market-orders. However, when we come to allow orders with variable quantities of goods this will need modifying.

An action can be written as $a=(s,p)$, where \textbf{s} $\in \{bid, ask\}$, and $p$ is a price. We suppose that only prices on a discrete price-grid are allowed.  This is partly for realism, and partly for simulational simplicity. For limit-orders, the agent chooses $p$ from the admissible range on its side of the book; for market-orders, the price is determined by the current touch ($p_{ask}$ for a market bid, $p_{bid}$ for a market ask), so each side admits a single market action. 

The limit-order action sets are discrete. We specify a probabilistic rule by which agents choose their actions based on the change in utility of an action. A limit bid placed at an extremely low price, or a limit ask at an extremely high price, would yield the largest utility change if filled (corresponding to the agent acquiring goods at almost no cost, or selling them for very high prices), but such orders are unlikely to attract a counter-order. We will introduce a probabilistic expiration rate for unfulfilled orders, but without correction, a sampling rule solely focussed on change in utility post-action would concentrate weight on these economically attractive, but practically infeasible actions. 

For agents to sample an action, we choose a probability distribution over actions which reflects the change to the agent's log-utility if the order is executed. Additionally, the distance to the touch should govern the agent's belief in how likely the order will execute. Agents will hope to increase their utility, but also take into account the fact that orders that will never get execute will not increase their utility.

Each potential action $a \in \mathcal{A}$ is assigned a weight $w(a)$ that is the product of two factors
\begin{equation}
w(a) = x_{\text{fill}}(a)\,\exp\bigl(\Delta \log U(a)\bigr).
\end{equation}
Here, $\Delta \log U(a) = \log U_{\text{after}}(a) - \log U_{\text{before}}(a)$, where $U_{before}$ and $U_{after}$ denote the agent's utility before and after taking action $a$, respectively, if it assumes that the order will eventually execute.  We choose a function, $x_{fill}$, which decreases with the distance of the proposed price from the touch.  

Specifically,  $x_{fill}$ is chosen to be a decreasing function of the distance of $p$ from the current touch (best bid/ask), and is utilised to weight the probability of an agent proposing price $p$. This function captures the decreasing likelihood of execution for orders placed further from the touch, and therefore acts as a multiplicative adjustment to the expected utility of the action, preventing placement of unrealistically low bids or high asks. For this model, we choose an exponential $x_{fill}$:

\begin{equation}\label{eq:x fill}
x_{fill}(k) = e^{-\lambda k} ,
\end{equation} 
where $\lambda$ is a constant. The distance from the touch, \textit{k}, is defined as:

\begin{equation}\label{eq k}
k = 
\begin{cases} 
\text{$p_{ask}$ - p} & \text{for } bids \\
\text{p - $p_{bid}$} & \text{for } asks.
\end{cases}
\end{equation} 
Note that $x_{fill} =1$ for market bids and asks, as market orders execute immediately, and the distance from the touch is 0.  

It is important to note the role of $\lambda$ within these weights. This constant controls the trade-off between execution probability and utility improvement. Larger values of $\lambda$ lead to a rapid decay in execution probability, causing agents to overwhelmingly favour market orders, whereas smaller values allow limit orders at non-zero distances from the touch to remain viable. In our simulations, we set $\lambda$ to 0.1, which yielded a good balance between market and limit order activity. 

The agent then samples an action according to the discrete probability distribution: 

\begin{equation}\label{eq: prob weights1}
\mathbb{P}(a) = \frac{w(a)}{\sum_{a' \in \mathcal{A}} w(a')}
\end{equation} 
This corresponds to drawing a uniform, random variable $y \in [0,1]$, and selecting the unique action whose cumulative probability interval (for some chosen ordering of the action-space) contains $y$. Actions are selected by sampling proportionally to their weights. 

\subsubsection{Order cancellation}

To prevent the book from being dominated by stale/infeasible orders, we can implement a cancellation mechanism for resting limit orders. If an order arrives at time $t_{\mathrm{arr}}$, its lifetime $\tau$ is drawn from an exponential distribution,
\begin{equation}
\tau \sim \mathrm{Exp}(\lambda_{\mathrm{ord}}),
\end{equation}
so that its expiration time is
\begin{equation}
t_{\mathrm{exp}} = t_{\mathrm{arr}} + \tau.
\end{equation}
Here $\lambda_{\mathrm{ord}}$ is the order-cancellation intensity, which we can take to be a fixed parameter, such that the mean resting lifetime of an order is $1/\lambda_{\mathrm{ord}}$.

At each timestep, after the newly selected agent has submitted an order and matching has been attempted, the book is scanned and any invalid resting orders are removed. An order is cancelled if any of the following conditions hold:
\begin{enumerate}
    \item its expiration time has passed, $t \geq t_{\mathrm{exp}}$
    \item its remaining quantity is numerically zero
    \item the submitting agent can no longer honour the order with its current inventory.
\end{enumerate}

The last condition is important because agents' inventories evolve over time through earlier trades. A bid posted at price $p$ and quantity $q$ is cancelled whenever the submitting agent no longer has sufficient money to fund it, i.e.
\begin{equation}
m < pq,
\end{equation}
and an ask is cancelled whenever the submitting agent no longer has sufficient goods to deliver, i.e.
\begin{equation}
g < q.
\end{equation}

In addition, self-trading is explicitly ruled out. If an incoming order encounters, at the top of the opposite side of the book, a resting order submitted by the same agent, that resting order is removed rather than matched. This acts as an immediate self-cancellation rule at the touch and prevents agents from trading with their own orders.

This cancellation mechanism serves two purposes. First, it gives the book a decaying memory, so that old orders do not persist indefinitely once market conditions have changed. Second, it ensures consistency between the visible order book and the agents' current budget constraints ensuring the resting book is a collection of live, feasible orders.

\subsection{Model limitations and discussion}

To clarify the relationship of the reversible exchange-economy benchmarks of \cite{CM}, and to anticipate aspects of the simulation results presented in later sections, several features of the model require explicit comment. 

The action-selection mechanism described in Section \ref{subsec:post-seeding} is asymmetric by construction. Agents propose actions according to a utility-weighted distribution which depends on the current order book state via $x_{fill}$, so the proposal kernel from any given microstate to another differs from the reverse kernel. Consequently, the dynamics do not satisfy detailed balance with respect to any known distribution, and so we cannot write a closed-form equilibrium measure for the order book analogous to those from models in \cite{LMC1} and \cite{LMC2}. This is a deliberate modelling choice. Evaluating the full normalisation of the utility-weighted proposal distribution over the complete order-book action space would be computationally impractical. Moreover, the reverse of a proposed action need not correspond to an accessible transition - liquidity may change, orders may remain unfilled and quoted prices may move between events. Consequently, symmetric proposal kernels and microscopic reversibility are not generally expected. The absence of detailed balance is therefore not a flaw to be corrected, but rather a property of the regime under study.

The exponential fill function is a modelling choice rather than a derived quantity, capturing the intuition that limit orders placed further from the touch are less likely to execute, and prevents the action-selection rule from placing arbitrarily greedy bids and asks at extreme prices. The specific, functional form of $x_{fill}$ is not central to the qualitative behaviour we report, although the value of $\lambda$ does shift the balance between market and passive activity. A more principled derivation of the fill function from microstructure considerations is left for future work. 

Order lifetimes are drawn from an exponential distribution with rate $\lambda_{ord}$. The exponential form is chosen for computational and analytical convenience. Empirical studies of real markets find that limit order resting times are heavy-tailed, with power-law tails \cite{Eisler2009}, however we do not expect the specific tail behaviour of the lifetime distribution to affect the equilibrium and entropy questions addressed in this paper. Cancellation enters our model as a decaying-memory mechanism that keeps the visible book consistent with agents' current budget constraints, and the precise form of the lifetime distribution is secondary to the existence of cancellation itself. 

A further simplification in the present model is that every order is for a fixed quantity of one good per order. Real limit-order books allow agents to specify both price and quantity, so the natural action space is the product of a price grid with a quantity grid. We restrict to a fixed quantity for computational rather than conceptual reasons. The action-selection step requires evaluating the utility-weighted distribution over the entire feasible action set at each timestep, and introducing a quantity dimension multiplies the cost of this evaluation by the number of admissible quantities at each price levels. This restriction has two consequences worth flagging. Firstly, the rate at which money and goods can be redistributed between agents is bounded, since each trade transfers exactly one unit of the good and a corresponding amount of money. Secondly, our model cannot exhibit volume-dependent price impact, partial fills or the queue-length effects arising when large orders sweep multiple price levels. These features are central to high-frequency market microstructure, but not central to the equilibrium and entropy questions addressed in this paper. 

Finally, agents in this model are heterogeneous in their Cobb-Douglas exponents, which we draw from independent uniform distributions, $\alpha, \eta \sim U(1+\epsilon, Y)$, where $\epsilon$ is a small constant to ensure the exponents are greater than 1, and $Y$ is the maximum value the exponent can take. This distribution provides a sufficiently rich population to test whether thermodynamic structure emerges generically, while ensuring the LOB at the seeding stage is not populated by many orders at the same prices.

These choices place our model in a regime that is closer to a real order book rather than the reversible exchange economies studied previously, at the cost of analytical tractability. This means that our equilibrium and entropy claims must be tested empirically. Sections 3 and 6 develop the necessary empirical diagnostics, and Section 7 demonstrates that, despite the lack of a known closed-form stationary distribution, the order book dynamics admit an approximately integrable entropy function consistent with thermodynamic predictions. 

\section{Tests of equilibrium}

Before studying contact between economies, we first test whether a single order-book economy settles to a statistically stationary regime. In thermal macroeconomics, equilibrium is understood not as the absence of trading, but as convergence to a stationary distribution over microstates, conditional on the conserved macro-quantities. It is a required axiom of the theory.  In the present model, these conserved quantities are the total amount of money and the total amount of goods.

\subsection{Equilibrium diagnostics}

We assess convergence to equilibrium empirically through several complementary diagnostics. We first compare the initial and final distributions of money and goods across agents. 

\subsubsection{Stationary distributions}
\label{sec:stationary-distributions}

We test three initial conditions, so that we can distinguish genuine relaxation from artefacts of the starting configuration. 

\begin{enumerate}
    \item All agents start at a single point in $(m,g)$ space, making the initial cross-sectional histogram a delta function. Successful equilibration requires that the histogram must broaden away from the delta (showing the dynamics are non-trivial), and it must stabilise in shape. Since the Cobb-Douglas exponents are drawn from a single connected distribution, the stabilised histogram should be unimodal. 
    \item Each agent's inventory is drawn independently from a random, uniform distribution. The initial distribution is already broad, so a successful equilibration test requires that the histogram does not collapse, drift systematically, or develop persistent multi-modality, but instead settles into a stable distribution.
    \item Half the agents start at (1000,1000) and half at (2000, 2000), with no other change to the population. The initial distribution has two well-separated peaks. If the order book enforces consistency in inventories, the bimodal structure should dissipate over time.
\end{enumerate}

\noindent Across all three cases, we ensure the total $M$ and $G$ are consistent for comparability.
\begin{figure}
    \centering
    \includegraphics[width=0.75\linewidth]{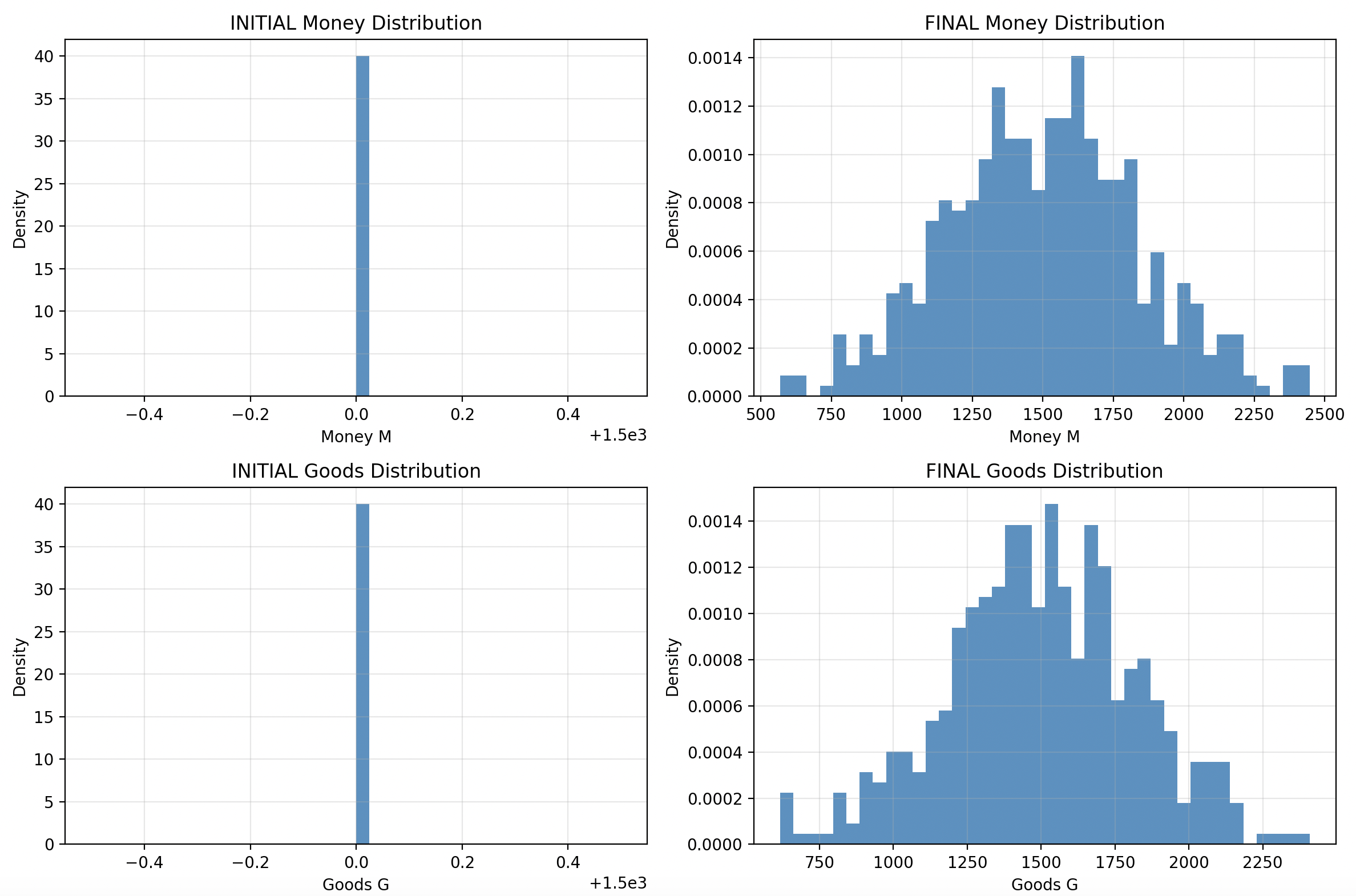}
    \caption{Initial vs final money and goods distribution for a LOB with $N = 500, M = 750,000$ and $G = 750,000$.}
    \label{fig:unimodal initialisation}
\end{figure}

\begin{figure}
    \centering
    \includegraphics[width=0.75\linewidth]{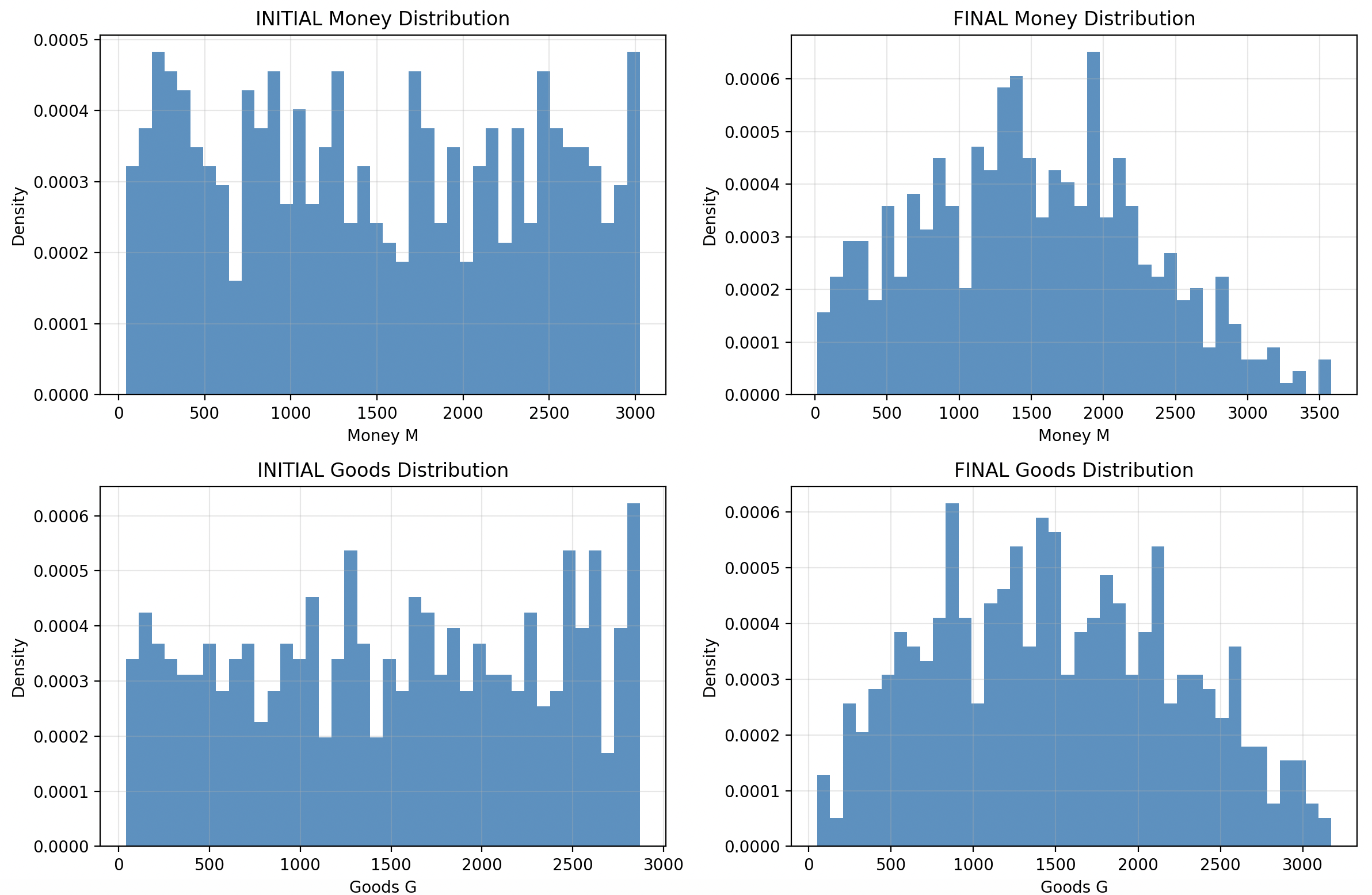}
    \caption{Initial vs final money and goods distribution for a LOB with $N = 500, M = 750,000$ and $G = 750,000$. Each agents' endowments generated randomly from a uniform distribution.}
    \label{fig:random initialisation}
\end{figure}
\begin{figure}
    \centering
    \includegraphics[width=0.75\linewidth]{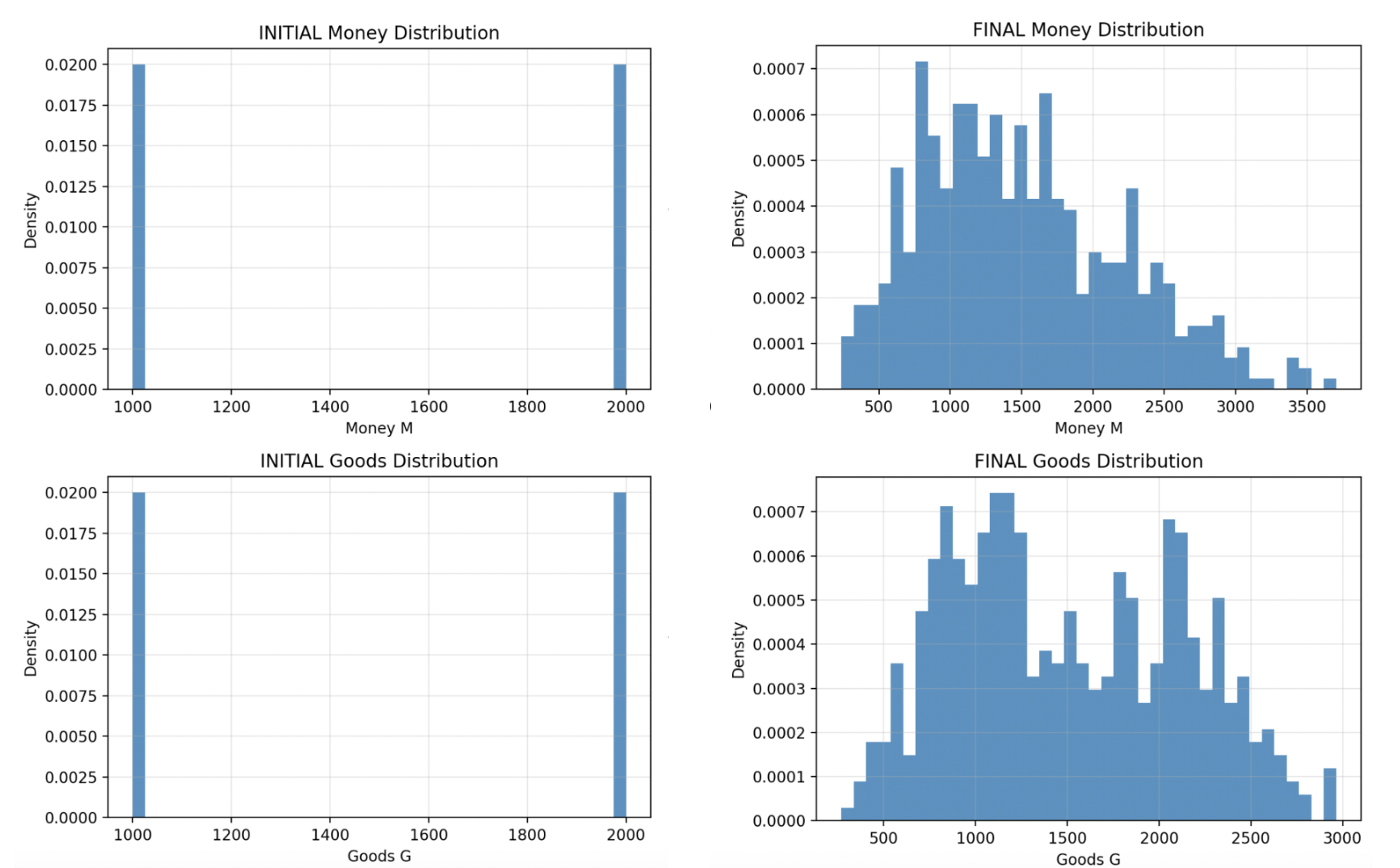}
    \caption{Initial vs final money and goods distribution for a LOB with $N = 500$, half the agents initialised with $(m, g) = (1000,1000)$, and half the agents initialised with $(m, g) = (2000,2000)$.}
    \label{fig:bimodal initialisation}
\end{figure}

\subsubsection{Findings}

Across all three cases, the cross-sectional distributions stabilise into broadly unimodal shapes (refer to Figures \ref{fig:unimodal initialisation}, \ref{fig:random initialisation}, \ref{fig:bimodal initialisation}). However, the mechanism by which this apparent unimodality is reached differs between cases, and is informative about the underlying dynamics. 

In the unimodal and random initialisations, after $1\cdot10^{8}$ timesteps, the distributions remain measurably different from each other. The unimodal case is narrower, with a spread of $450$ and $335$ for money and goods holdings respectively, and the random case has a larger spread, with holdings of money and goods at $777$ and $732$ respectively. However, the two cases are seen to be evolving toward each other when runtime is extended from $1\cdot10^{8}$ to $1.1\cdot10^{8}$ timesteps, as the Wasserstein-1 distance\footnote{Also known as the Kantorovich-Rubinstein distance; for probability distributions in 1D, as here, this is the integral of the absolute value of the difference between the cumulative distributions; for more explanation, see Sec.~\ref{sec:distcge}.} between them decreases from $368$ to $275$ for money holdings, and the distance for goods holdings decreases from $362$ to $348$. The decrease is more pronounced in money than in goods, but is consistent with slow convergence to a common asymptotic distribution in both. We cannot directly verify convergence within accessible simulation time.

The bimodal case behaves qualitatively differently. The distribution appears broadly unimodal at long runtimes, but this is achieved through the rich/poor subgroups' growth of spread rather than through any nett flow of wealth between subgroups. Tracking subgroup average $M$ and $G$ holdings of the two subgroups shows that they stay frozen at their initial values. This reflects a structural feature of interacting with price-mediated exchange. An agent's indifference price depends on the ratio of money to goods, rather than on absolute holdings.

In the bimodal initialisation, both subgroups of agents are scaled proportionally in money and goods, so they begin with identical indifference prices despite very different total wealth. Since order book trading is mediated through marginal-utility comparisons at quoted prices, there is no direct mechanism to drive nett wealth transfer between both populations. Two distinct phenomena are therefore at work. Within each subgroup, diffusive mixing of money and goods proceeds on a slow timescale, which broadens the internal distributions. Between subgroups in the bimodal case, the price-matching structure removes the mechanism by which nett wealth could flow, and the separation of subgroup averages persists. The apparent unimodality of the pooled distribution is a consequence of the first mechanism rather than the second. 

This failure of convergence to a unique stationary distribution given total money and goods means that our order-book economy does not fit in the thermal macroeconomic framework of \cite{CM}.  It could be that price-mediated exchange is insufficient to achieve convergence to a unique equilibrium, or at least might be too slow to be effective. Nonetheless, we continue our investigation because it may well be that the theory applies more generally than to just systems satisfying the axioms.

\subsubsection{Stationary distribution against Cobb-Douglas distribution}

For further simulations, we will consider order-book economies where all agents have the same initial holdings of money and goods for consistency. A natural next question is whether its stationary distribution coincides with the heterogeneous Cobb-Douglas distribution that one would predict analytically from the agents' utility functions. Perfect agreement is not expected, because the agents' behaviour depends on other things besides their utility functions, such as $x_{fill}$. 

The CD prediction for each agent's mean stationary holdings is:
\begin{equation}
\overline{m_{i}^{CD}} = \frac{\eta_i}{\sum_j{\eta_j}}\cdot M,
\end{equation}
\begin{equation}
\overline{g_{i}^{CD}} = \frac{\alpha_i}{\sum_j{\alpha_j}}\cdot G. 
\end{equation}
This is the prediction obtained from reversible pairwise exchange dynamics with Cobb-Douglas weighted outcome as seen in\cite{M26}. 

\begin{figure}
    \centering
    \includegraphics[width=0.75\linewidth]{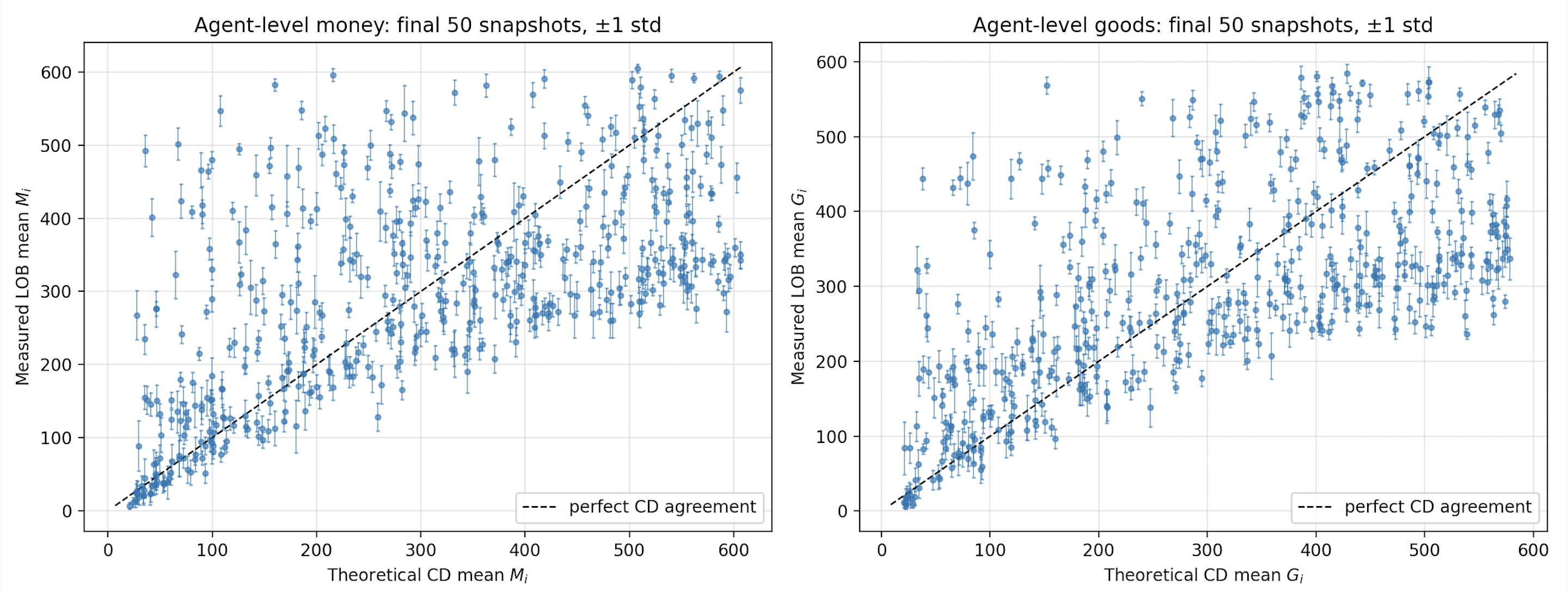}
    \caption{Per-agent inventory holdings at the LOB stationary distribution versus the Cobb-Douglas prediction for money (left) and goods (right). Points show time-averaged holdings over the final 50 samples ($\pm 1$ standard deviation). The correlation $r$ is 0.629. }
    \label{fig:means}
\end{figure}

To test whether the order-book realises this prediction, we ran a single order-book economy of 500 agents for $10^8$ steps, with $(m,g) = 300$ for each agent. We computed the time-averaged, per-agent inventory of $\overline{m_i},\overline{g_i}$ and compared against the Cobb-Douglas prediction. They are shown in Figure~\ref{fig:means}.

The measured per-agent inventories correlate with the CD prediction at $r = 0.6$ for both money and goods. This means the order book has its own stationary distribution that is correlated with but distinct from the heterogeneous CD distribution. We return to this point in Section \ref{sec:entropy results} where we show that that despite this microscopic discrepancy, the macroscopic entropy function nevertheless agrees with the Cobb-Douglas prediction.

\subsubsection{Market Observables}
\begin{figure}
    \centering
    \includegraphics[width=0.75\linewidth]{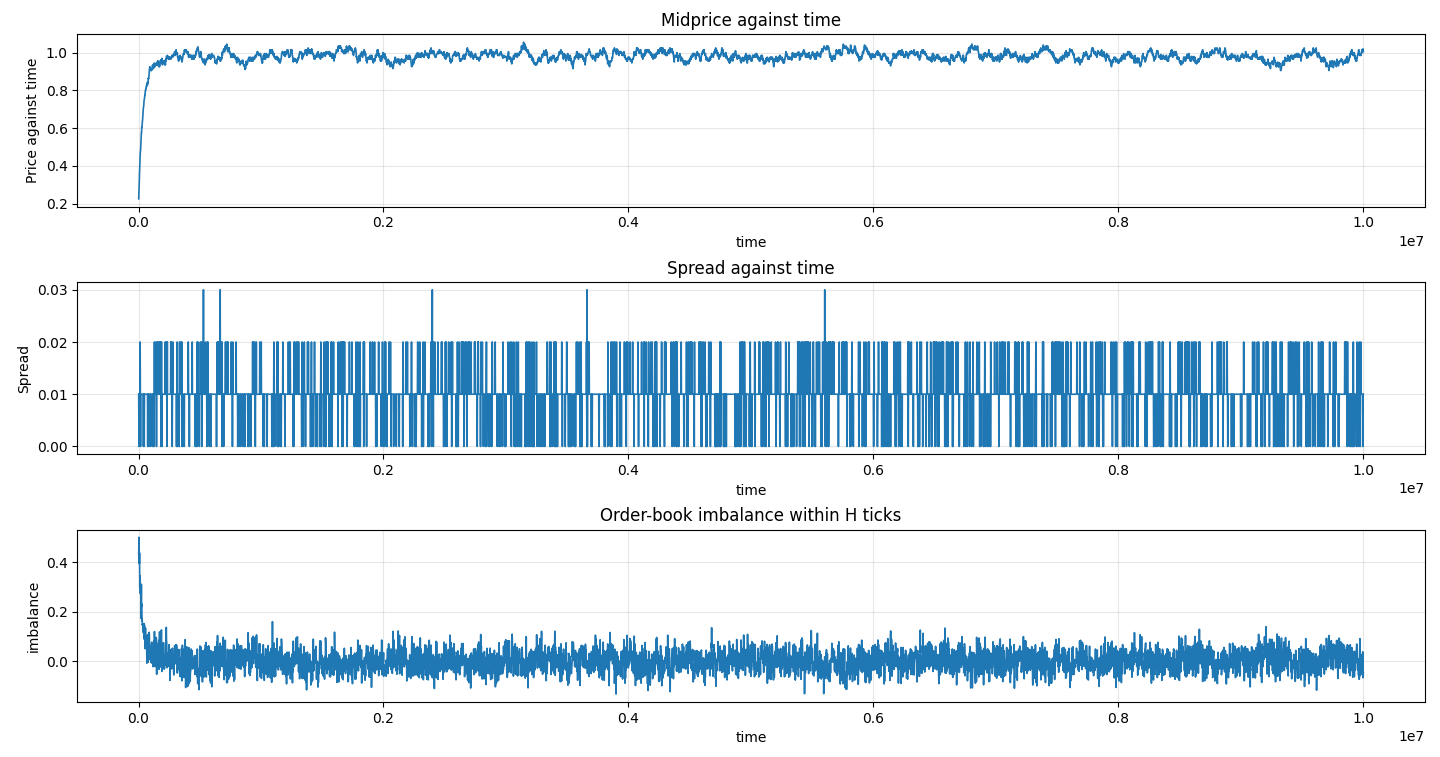}
    \caption{Midprice, spread and imbalance against time for an LOB initialised with $N = 50$, $M = 5000$ and $G = 5000$.}
    \label{fig:OBstats}
\end{figure}

Another test of equilibrium is to examine market observables derived from the order-book itself, namely the midprice,
\[
p_{\mathrm{mid}}(t)=\frac{p_{\mathrm{bid}}(t)+p_{\mathrm{ask}}(t)}{2},
\]
the spread,
\[
s(t)=p_{\mathrm{ask}}(t)-p_{\mathrm{bid}}(t),
\]
and an order-book imbalance computed from resting depth near the touch. If the system approaches stationarity, these observables should fluctuate around stable levels instead of displaying persistent trends. This is exactly what is observed in the simulations after the initial transient; the midprice, spread, and imbalance all enter a regime of bounded, random fluctuations. See Figure~\ref{fig:OBstats}.

\begin{figure}
    \centering
    \includegraphics[width=0.75\linewidth]{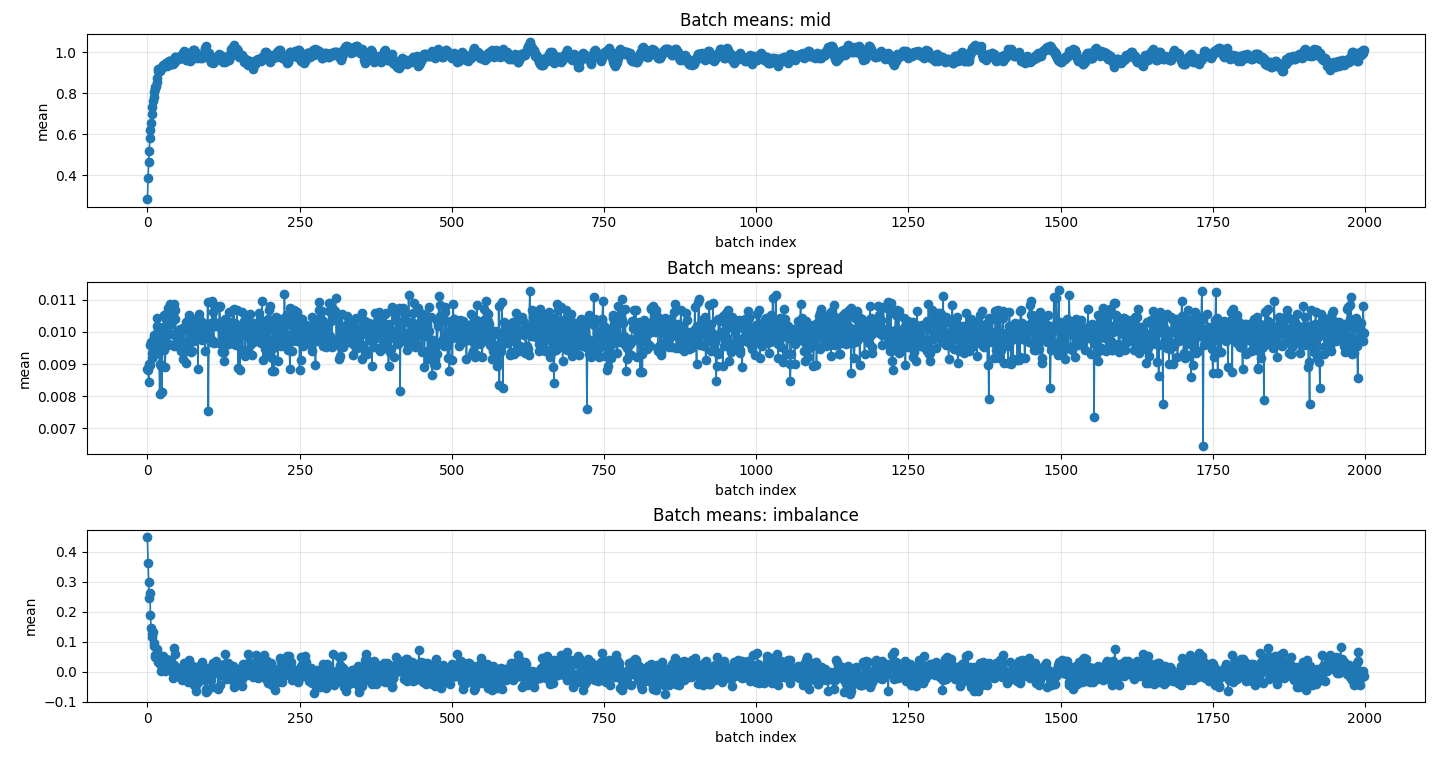}
    \caption{Batch means of midprice, spread and imbalance against time for an LOB initialised with $N = 50$, $M = 5000$ and $G = 5000$.}
    \label{fig:batch}
\end{figure}

To detect any residual drift in market observables, we can compute batch means by partitioning each time series into non-overlapping windows and averaging within each window. In a stationary regime, successive batch means should fluctuate around a constant level instead of having systematic trends, which is observed in simulation. See Figure~\ref{fig:batch}.

\subsection{Distributional convergence}
\label{sec:distcge}

For a more quantitative test of convergence, we can compare empirical distributions across rolling windows of the simulation. For each observable $X_t$, we can compute the the Wasserstein-1 distance between successive windows, which measures the minimal 'mass transport' required to move one empirical distribution to another, so can detect both pointwise differences as well as changes in location and dispersion.

For two windows of observations, we first sort the samples. We then approximate the empirical quantile functions of the two windows on a common grid of quantile levels \(q \in [0,1]\), using linear interpolation. The Wasserstein--1 distance is then estimated as the mean absolute difference between these interpolated quantile functions:
\[
\widehat W_1(\mu,\nu)
=
\frac{1}{n}\sum_{k=1}^{n}
\left|Q_\mu(q_k)-Q_\nu(q_k)\right|,
\]
where \(Q_\mu\) and \(Q_\nu\) denote the empirical quantile functions of the two windows, and \(n\) is the smaller of the two sample sizes. In one dimension, this is a discrete approximation to the standard representation:
\[
W_1(\mu,\nu)=\int_0^1 \left|F_\mu^{-1}(u)-F_\nu^{-1}(u)\right|\,du.
\]
For the midprice, spread, and imbalance series, we apply this procedure to rolling time windows of fixed length. For money and goods distributions, we compare cross-sectional distributions across agents. To reduce sampling noise, we pool multiple consecutive snapshots by concatenating agent holdings across time, forming a larger empirical sample before computing the Wasserstein distance.

\begin{figure}
    \centering
    \includegraphics[width=0.75\linewidth]{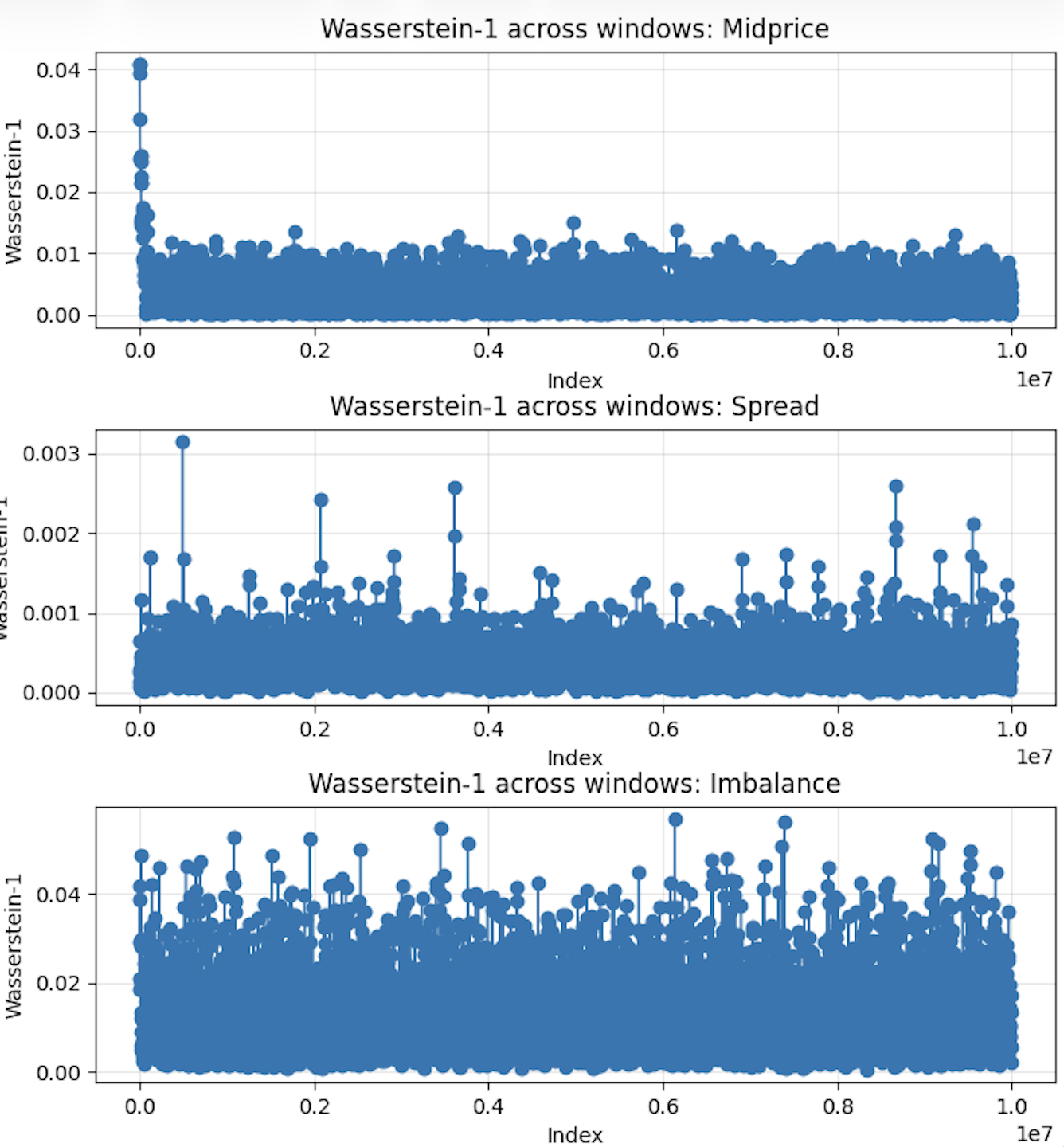}
    \caption{Wasserstein-1 distances of midprice, spread and imbalance against time for an LOB initialised with N = 50, M = 5000 and G = 5000.}
    \label{fig:Wasserstein}
\end{figure}

In each case, the distances stabilise at low, fluctuating levels. See Figure \ref{fig:Wasserstein}. This behaviour is what one expects from a system that has entered a stationary regime, where adjacent windows are not systematically different, and remaining discrepancies can be attributed to finite-sample noise.

\subsection{Time-averaged agent holdings}

Another useful diagnostic is to track the running time-averages of money and goods for a subset of agents. In a stationary regime, these should settle progressively, even though underlying holdings continue to fluctuate. Our simulations depict this behaviour, see Figures 8-10; individual agents have their holdings fluctuate persistently, with the time-averaged values becoming increasingly stable. It should also be noted that one unit of time (one timestep) in the simulations and graphs refers to one agent action attempt. 

\begin{figure}
    \centering
    \includegraphics[width=0.75\linewidth]{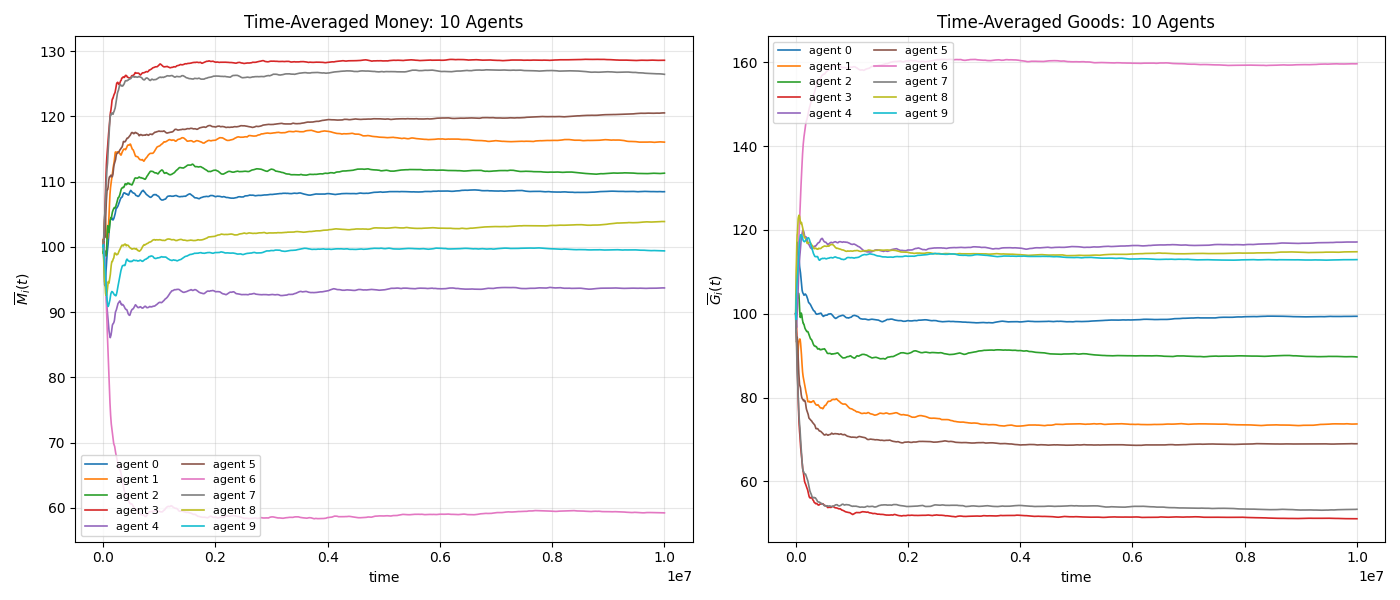}
    \caption{Average money and goods holdings for 10 agents, for an LOB initialised with N = 50, M = 5000 and G = 5000.}
    \label{fig:placeholder}
\end{figure}
\begin{figure}
    \centering
    \includegraphics[width=0.75\linewidth]{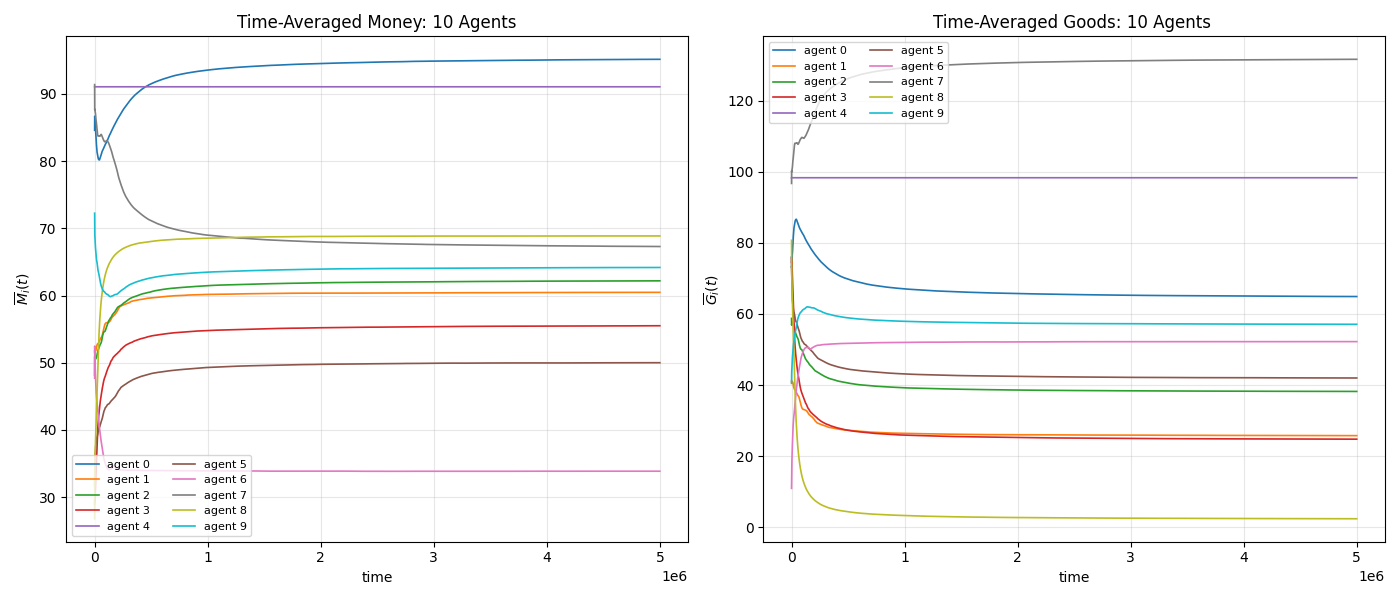}
    \caption{Average money and goods holdings for 10 agents, for an LOB with N = 50, and $m \sim \mathrm{Uniform}[1,100]$ and $g\sim \mathrm{Uniform}[1,100]$. }
    \label{fig:placeholder}
\end{figure}
\begin{figure}
    \centering
    \includegraphics[width=0.75\linewidth]{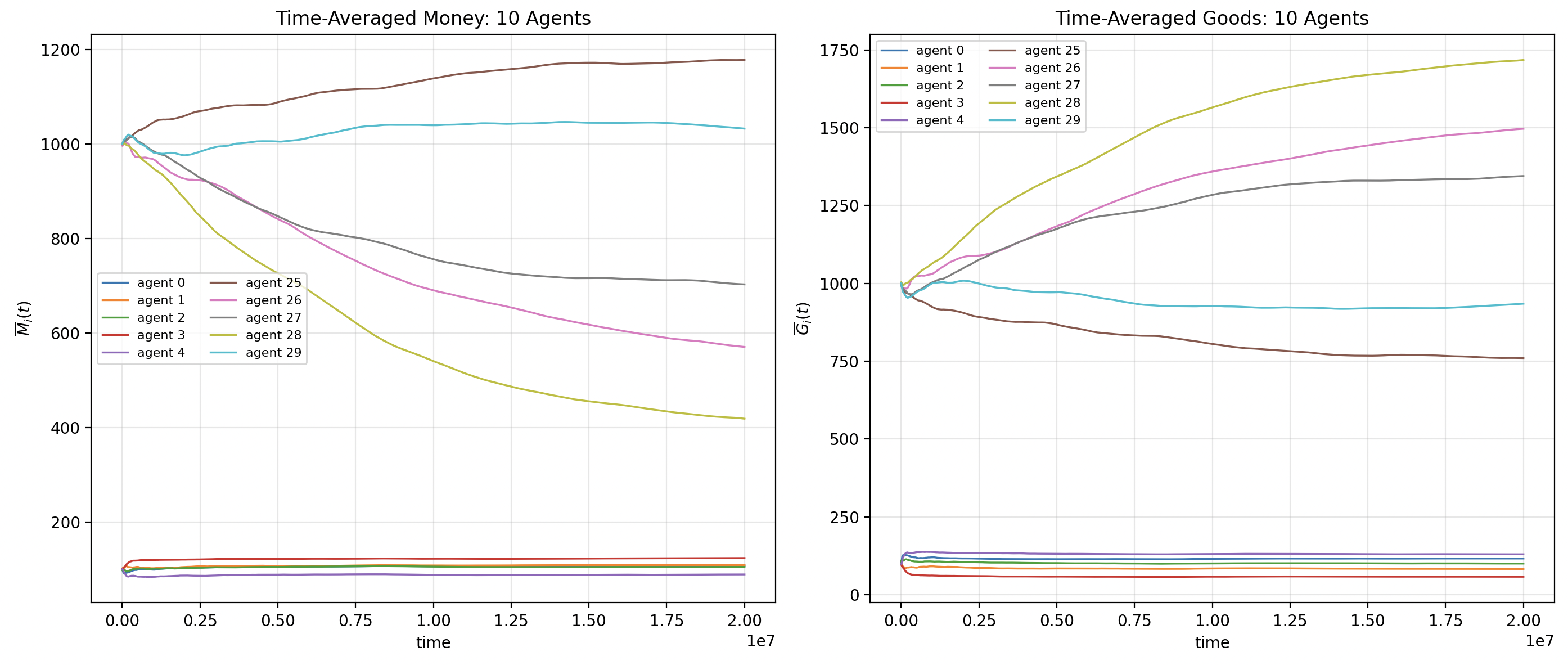}
    \caption{Average money and goods holdings for 10 agents, for an LOB with N = 50, half of the agents initialised with (m, g) = (100, 100) and half of the agents initialised with (m, g) = (1000,1000).}
    \label{fig:placeholder}
\end{figure}

\subsection{Discussion}

The diagnostics in this section show that the order-book economy relaxes to a statistically stationary regime at the level of market observables. Midprice, spread and order-book imbalances lose their initial drift, batch means stabilise and windowed Wasserstein-1 distances fall to low fluctuating levels. Additionally, the time-averaged agent holdings settle to persistent long-run levels. 

However, comparing cross-sectional, agent-level distributions across initialisations reveals two qualitatively different sources of non-convergence at the agent level. The first is diffusive slow mixing. Under the unit-quantity trading scheme, each trade transfers a fixed amount of goods at a quoted price, producing small changes in agent wealth per-trade. Therefore, we notice a slow evolution of cross-sectional spreads, and at $10^8$ timesteps, the unimodal and random initialisations have not equilibrated to a common, cross-sectional distribution. 

The second such non-convergence is the lack of mixing arising from the price-mediation mechanism. When half of the agents are initialised at $(m,g)=(100,100)$ and half at $(m,g)=(1000,1000)$, we see the subgroups' mean money and goods holdings not moving. The key reason is that an agent's indifference price depends on the ratio of money to goods rather than on absolute wealth. In the bimodal setup, rich and poor agents therefore begin with similar marginal rates of substitution, despite very different absolute endowments. Since the LOB mechanism coordinates trade primarily through prices, there is no driving force to transfer wealth across subgroups, and bimodality fading is mainly reached through the spreads of the holdings of the subgroups increasing rather than their means converging. This helps explain why wealth disparities between the two subgroups remain, and why the bimodal distribution takes longer to dissipate to a unimodal one. This observation is important for later contact experiments between two order books, where equalisation of prices across books does not necessarily imply equalisation of money and goods across them. 

A final observation is that price-based observables appear to equilibrate faster than agent holdings. The midprice and spread settle relatively quickly, whereas the redistribution of money and goods across agents occurs on a longer timescale. This separation of timescales is economically important, as it suggests that the book can reach a stationary pricing regime before the underlying wealth allocation has fully converged. 

\section{Two order-books in contact}

We next study contact between two independently equilibrated limit-order book economies. In \cite{CM}, contact between economies is defined by enlarging the set of admissible exchanges between them. In the present model, we implement this idea by allowing agents (after contact) to evaluate and route orders to either of the two books rather than only to their home economy. This leads to transfer of money and goods between the two economies.

\subsection{Contact methodology}

For simplicity, we take the two economies to have the same number of agents. Each economy contains \(N\)  agents with heterogeneous Cobb--Douglas utilities,
\[
U_i(m_i,g_i)=m_i^{\eta_i-1}g_i^{\alpha_i-1},
\]
and trades in units of fixed size \(Q_{\mathrm{trade}}=1\). To isolate the effect of contact rather than heterogeneity of preferences, the two books are populated with agents sharing the same arrays of exponents \(\{\alpha_i,\eta_i\}\), but belonging to one of two limit-order book economies. Thus, any asymmetry after contact arises from differences in macrostate or order-book configuration rather than from differences in the underlying preference distribution.

The simulation proceeds in three phases. First, a short seeding stage is used to generate initial liquidity for both books independently. Second, the two books evolve independently for a long equilibration period. Third, after contact time \(t_c\), agents chosen from the union of both populations evaluate feasible actions on both books. More precisely, if agent \(i\) belongs to book \(A\), then before contact, the feasible action set is constructed only from prices and touch levels in book \(A\). After contact, the same agent evaluates actions in both \(A\) and \(B\), and samples from the union of these weighted actions. The same holds symmetrically for agents from book \(B\).

For each candidate action, the utility increment is computed exactly as in the single-book model, with passive orders down-weighted by an exponential function based on distance from the current touch. Actions are then sampled proportionally to shifted utility weights. If the selected action generates an immediate crossing trade, the proposed exchange is accepted with probability $P_{accept}$, as before. This preserves the same execution rule before and after contact, the only change being that the proposal set now contains opportunities from both books.

To study the effect of contact, we record the total money and goods held by the home populations of books \(A\) and \(B\), the best bid and ask in each book and the prices of incoming local and foreign orders. A trade is defined as cross-economy if the buyer and seller originate from different books. 

\subsection{Equal books in contact}

\begin{figure}
    \centering
    \includegraphics[width=0.75\linewidth]{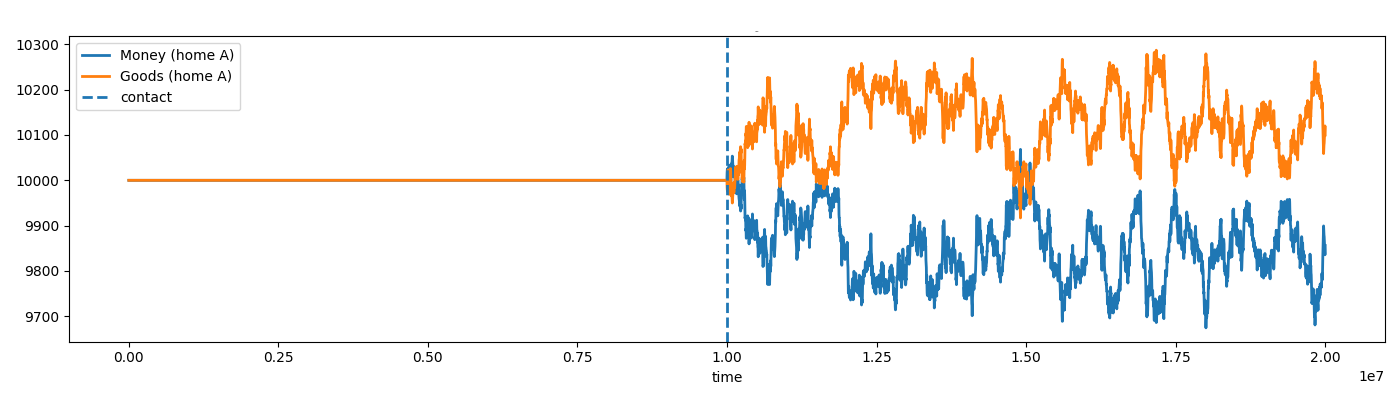}
    \caption{$M$ and $G$ against time for LOB A, when two equal LOBs (A and B) put into contact. Both LOBs initialised with $N = 100$, $M = 10,000$ and $G = 10,000$.}
    \label{fig:2 equal books}
\end{figure}
\begin{figure}
    \centering
    \includegraphics[width=0.75\linewidth]{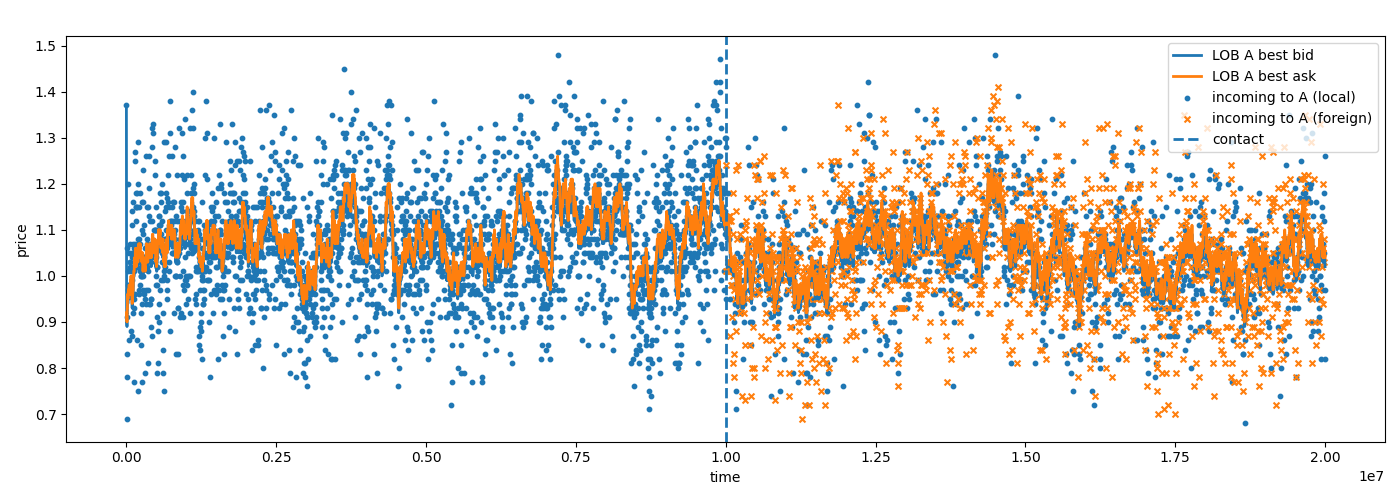}
    \caption{Spread of LOB A against time, for two equal LOBs (A and B) put into contact. Both LOBs initialised with $N = 100$, $M = 10,000$ and $G = 10,000$.}
    \label{fig:2 equal books spread}
\end{figure}

\begin{figure}
    \centering
    \includegraphics[width=0.75\linewidth]{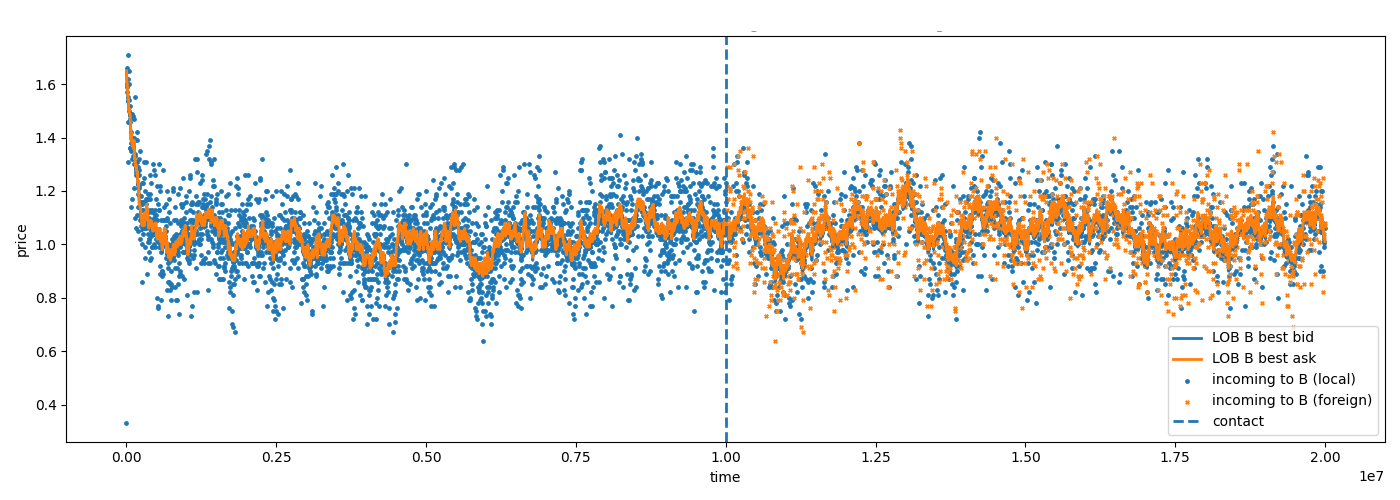}
    \caption{Spread of LOB B against time, for two equal LOBs (A and B) put into contact. Both LOBs initialised with N = 100, M = 10,000 and G = 10,000}
    \label{fig:2 equal books spread 2}
\end{figure}

We first consider the benchmark case in which the two books are initialised with the same macro observables, $M$ and $G$. In the runs reported here, both books contain 100 agents and start with equal per-agent money and goods. 

After contact, the home populations of A and B fluctuate around a common level, with no systematic nett flow between them. See Figure \ref{fig:2 equal books}. This is expected; the two books begin with equal endowments and similar midprices, so there is no driver for a one-way exchange.

However, even in this symmetric setting, the two books are not microscopically identical at the moment of contact. Due to independent equilibration, the books have differing bid-ask configurations, queue depths and differences in instantaneous midprices. Once contact is allowed, these small price discrepancies are sufficient to generate transient cross-book trading until they are removed. As a result, the post-contact totals of A and B may settle at values slightly displaced from their pre-contact equality, even though no further systematic flow occurs once the prices have aligned. Refer to Figure \ref{fig:2 equal books}.  This is the first illustration of a structural feature of order book contact, where wealth distribution is a secondary outcome of price mediation, not a primary driver of equilibration.

\subsection{Books with unequal macro-endowments}

We next consider cases where the books differ in their initial macro observables. Two qualitative regimes emerge.

First, when the books differ in money or goods so that their midprices are different at contact. Refer to Figure \ref{unequal books spread 1} and \ref{unequal books spread 2}. We observe that the dominant mechanism is again arbitrage across the books; agents route orders toward the more attractive foreign prices, buying in the cheaper book and selling in the more expensive one. In the simulations, money and goods tend to flow between economies until the books reach a common pricing regime. We observe that money does not necessarily flow from 'money-rich' to 'money-poor', as with the goods, but rather flows are seen as a result of this midprice equilibration. Once the prices have equalised, the books settle at totals that may differ from each other, and no further net transfer occurs even if $M_{A} \neq M_{B}$ and $G_{A} \neq G_{B}$ at the new equilibrium. This is a clear departure from the reversible exchange economies of \cite{LMC1,LMC2,M26}, where flows of conserved quantities continue until the absolute holdings themselves equalise.  

\begin{figure}
    \centering
    \includegraphics[width=0.75\linewidth]{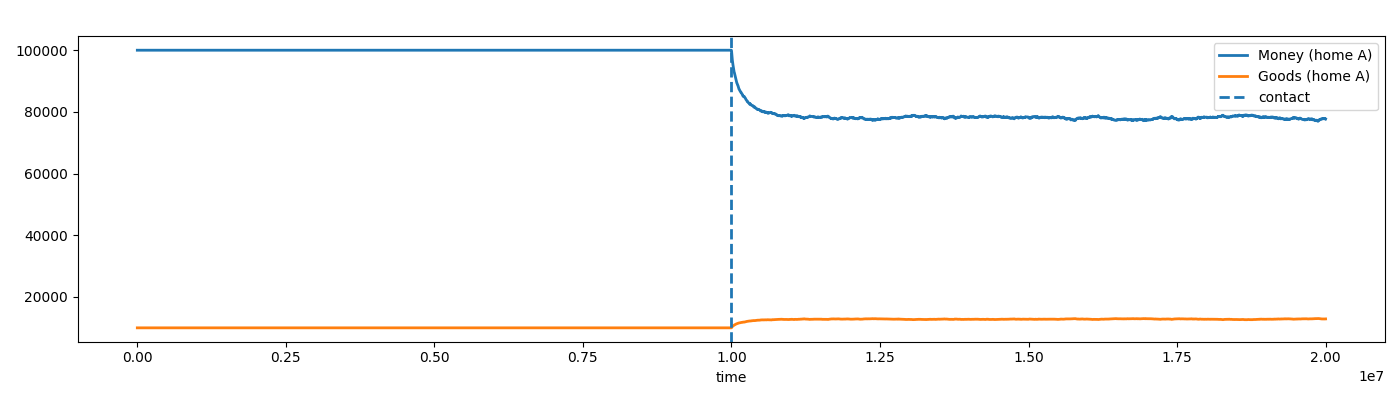}
    \caption{Time evolution of M and G for LOB A when two LOBs (A and B) are put into contact with different M endowments. LOB A initialised with N = 100, M = 100,000, G = 10,000 and LOB B initialised with N = 100, M = 10,000 and G = 10,000}
    \label{unequal books 1}
\end{figure}
\begin{figure}
    \centering
    \includegraphics[width=0.75\linewidth]{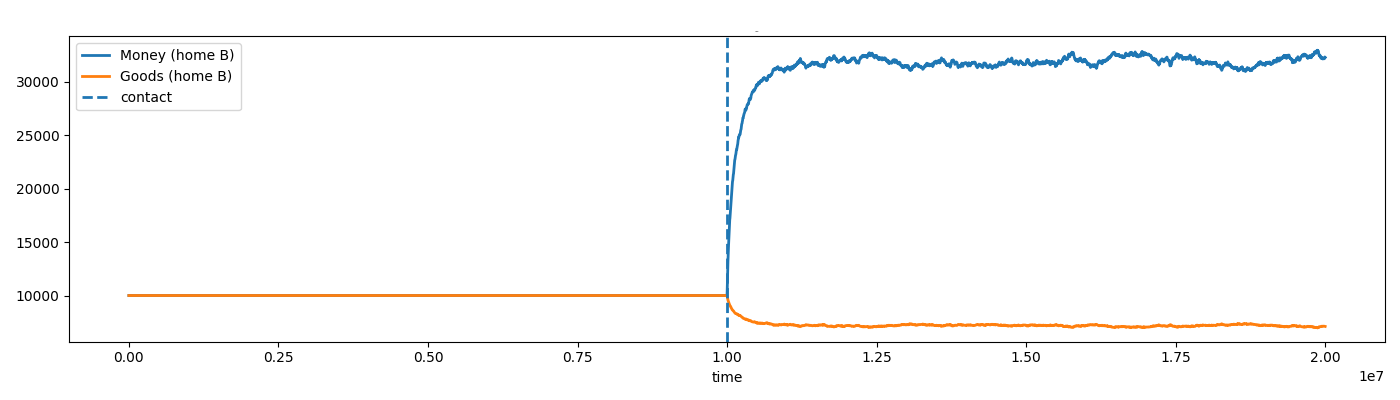}
    \caption{Time evolution of M and G for LOB B when two LOBs (A and B) are put into contact with different M endowments. LOB A initialised with N = 100, M = 100,000, G = 10,000 and LOB B initialised with N = 100, M = 10,000 and G = 10,000}
    \label{unequal books 2}
\end{figure}
\begin{figure}
    \centering
    \includegraphics[width=0.75\linewidth]{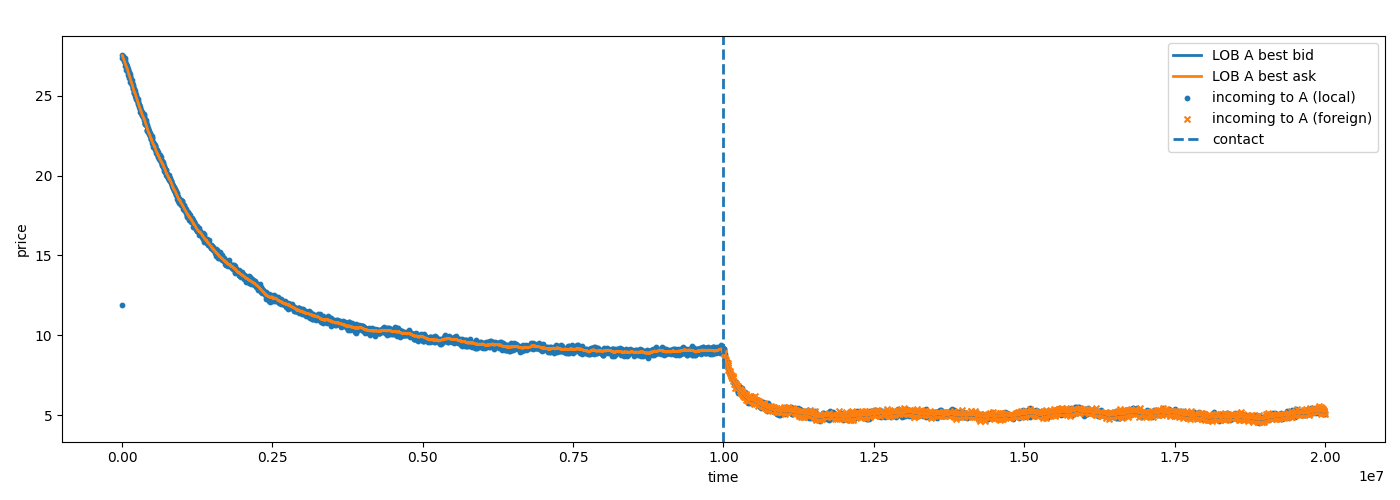}
    \caption{Spread against time for LOB A when two LOBs (A and B) are put into contact with different M endowments. LOB A initialised with N = 100, M = 100,000, G = 10,000 and LOB B initialised with N = 100, M = 10,000 and G = 10,000}
    \label{unequal books spread 1}
\end{figure}
\begin{figure}
    \centering
    \includegraphics[width=0.75\linewidth]{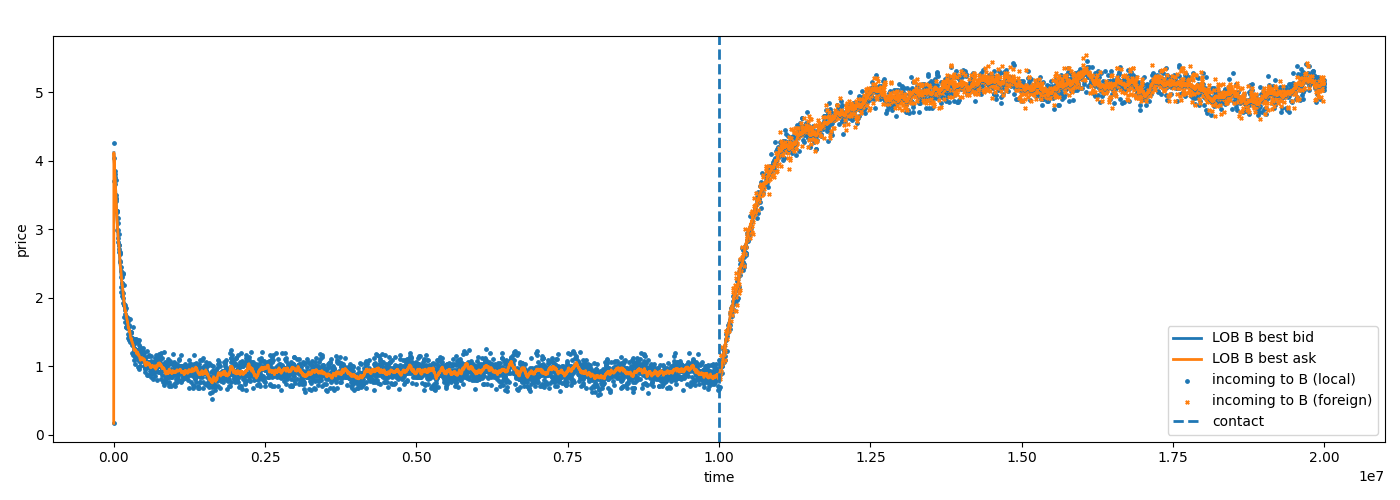}
    \caption{Spread against time for LOB B when two LOBs (A and B) are put into contact with different M endowments. LOB A initialised with N = 100, M = 100,000, G = 10,000 and LOB B initialised with N = 100, M = 10,000 and G = 10,000}
    \label{unequal books spread 2}
\end{figure}

The second regime is such that the two books are initialised with substantially different total endowments, but scaled proportionally in money and goods so that their indifference prices at contact are similar. Here, the asymmetry between the books is large in terms of endowments, but invisible to the price-mediation mechanism. We observe in Figures \ref{unequal books 1} and \ref{unequal books 2} that there is little nett transfer of money and goods, even though the \textit{macroscopic disparity} between books is larger. 

This is a sharper version of the same mechanism, where action selection in the order book is fundamentally price-based. When the two books price the good similarly, there is no utility advantage to routing orders across books, therefore there exists no driving force for cross-economy flow. Importantly, this is not a slow process that would eventually equalise the books given enough time. With no price gradient to drive trade, there is no equilibration mechanism, reflecting the same phenomenon from \ref{sec:stationary-distributions}, where net flows between rich and poor subgroups were not observed due to their proportionally-scaled endowments producing similar indifference prices. Refer to Figures \ref{unequal books spread 1} and \ref{unequal books spread 2}.

\begin{figure}
    \centering
    \includegraphics[width=0.75\linewidth]{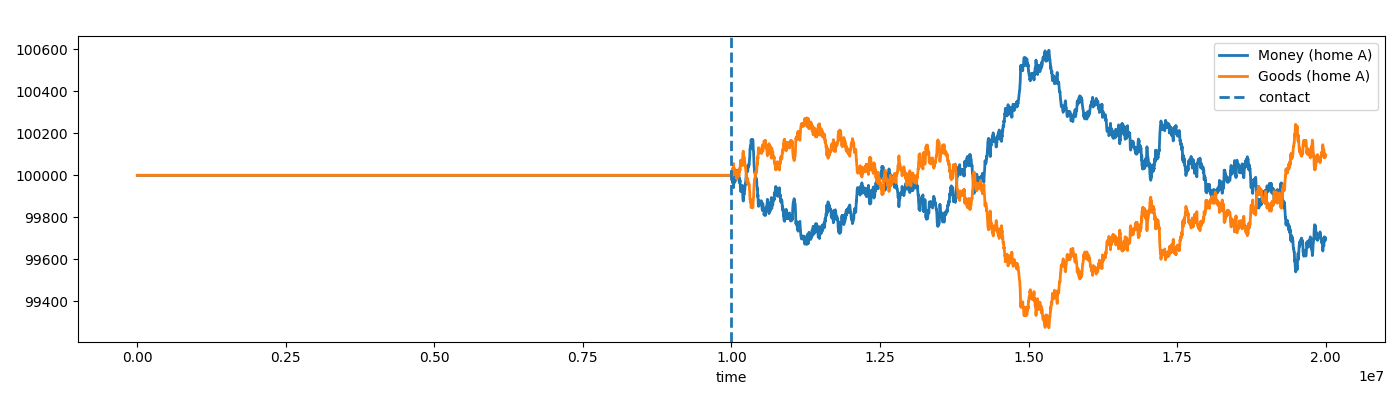}
    \caption{Time evolution of M and G for LOB A when two LOBs (A and B) are put into contact with different M and G endowments. LOB A initialised with N = 100, M = 100,000, G = 100,000 and LOB initialised with N = 100, M = 10,000 and G = 10,000}
    \label{fig:placeholder}
\end{figure}
\begin{figure}
    \centering
    \includegraphics[width=0.75\linewidth]{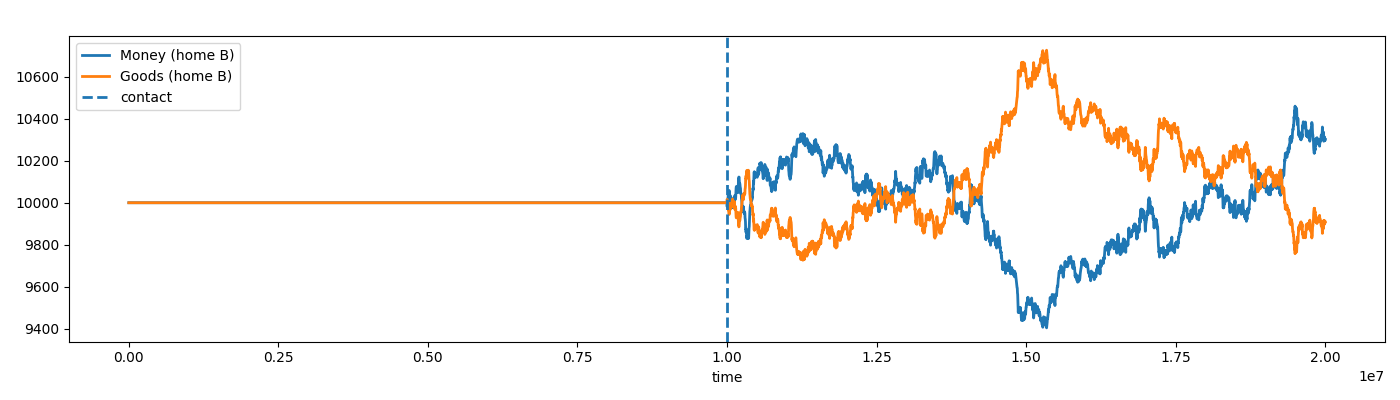}
    \caption{Time evolution of M and G for LOB B when two LOBs (A and B) are put into contact with different M and G endowments. LOB A initialised with N = 100, M = 100,000, G = 100,000 and LOB initialised with N = 100, M = 10,000 and G = 10,000}
    \label{fig:placeholder}
\end{figure}
\begin{figure}
    \centering
    \includegraphics[width=0.75\linewidth]{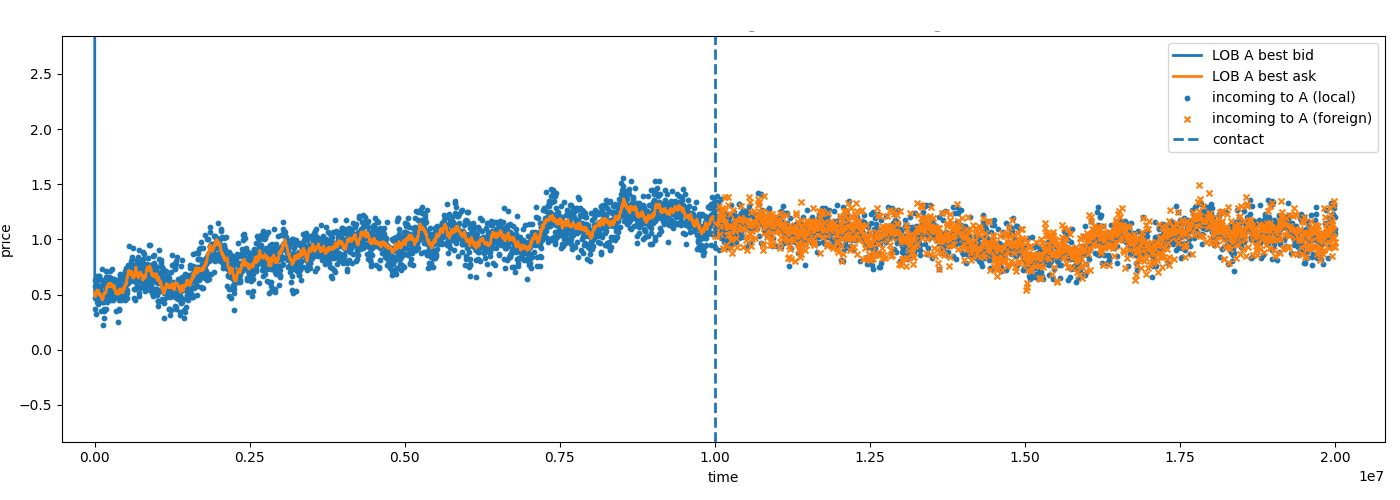}
    \caption{Spread against time for LOB A when two LOBs (A and B) are put into contact with different M and G endowments. LOB A initialised with N = 100, M = 100,000, G = 100,000 and LOB initialised with N = 100, M = 10,000 and G = 10,000}
    \label{fig:placeholder}
\end{figure}
\begin{figure}
    \centering
    \includegraphics[width=0.75\linewidth]{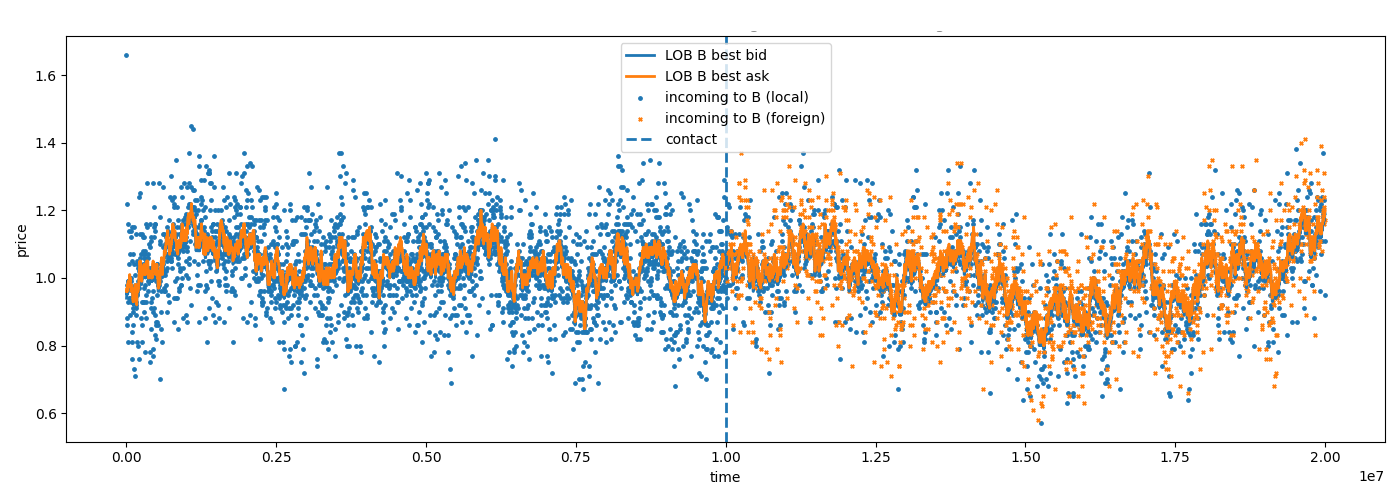}
    \caption{Spread against time for LOB B when two LOBs (A and B) are put into contact with different M and G endowments. LOB B initialised with N = 100, M = 100,000, G = 100,000 and LOB initialised with N = 100, M = 10,000 and G = 10,000}
    \label{fig:placeholder}
\end{figure}

The simulations therefore suggest that, for this form of LOB contact, the dominant variable governing the dynamics is price. Once two books are coupled, agents exploit cross-book price differences rapidly, and this drives the system toward a common midprice. By contrast, redistribution of the underlying holdings is secondary, and only occurs as a result of the economies heading towards a common midprice.

This behaviour differs in an important way from the exchange economies studied in \cite{LMC1, LMC2, M26}.  In those models, interactions are typically driven directly by differences in agent endowments or marginal utilities, and the dynamics act to redistribute conserved quantities until a common equilibrium state is reached. As a result, equilibration is naturally expressed in terms of flows of wealth or goods between subsystems.

An important precedent for our findings is the price-sensitive agent extension introduced by Luo et al. in \cite{LMC2}. Their framework supplements the reversible exchange economy with agents who condition their willingness to trade on the price at which exchanges occur, rather than accepting any pairwise reallocation that improves their utility. Within this extension, Luo et al. suggest that introducing price sensitivity could break standard thermodynamic equilibration, in a manner consistent with what we observe here. When two economies are placed in contact and agents trade only at acceptable prices, conserved quantities no longer flow simply along intensive-variable gradients, and equilibration becomes dependent on the existence of price differences between subsystems, in the same way observed here. 

Our order-book results can be read as taking this observation to its natural limit. Where Luo et al.'s price-sensitive agents partially condition their trading on price, agents in the order book only trade at quoted prices, and there is no mechanism in our model for an exchange to occur at any price other than what the order book offers. Price-mediation is thus not an additional rule layered on top of utility-maximising exchange, but the only way exchange can occur.

\section{Contact with an external trader}

To probe the equilibrium price of a single limit-order-book economy, we next put the system in contact with an external trader. The role of the external trader in thermal macroeconomics is analogous to a bath or reservoir in thermal physics \cite{LMC1}, offering trades at an externally specified price to allow for measurement of the resulting nett flux into or out of the economy. This provides an operational way to infer the internal equilibrium price of the book.

\subsection{Methodology}

The external trader is introduced as an additional trading counterparty that interacts with the order book's agents with a fixed probability at each timestep. On each such interaction, the trader is assigned a side, bid or ask, with equal probability. If a trade between the external trader and a book agent decreases the agent's utility, it is accepted with a probability equal to the ratio of the agent's utility after the action to their utility before. We then measure the resulting nett goods that flow into the system. Writing the trader's money inventory as \(M_{\mathrm{bath}}\), we define
\[
J_M = -\frac{\Delta M_{\mathrm{bath}}}{\Delta t}.
\]
Under this sign convention, \(J_M>0\) means that the trader loses nett money to the book, so that the trader's price is too high relative to the system's internal price; conversely, \(J_M<0\) means that the book buys more goods from the trader than it sells, so that the trader's price is too low.

To estimate the equilibrium price, we vary the trader's price \(\mu\) and compute the corresponding average flux \(J_M(\mu)\). We then use a bracketing and bisection root-finding procedure to locate the value \(\mu^\ast\) for which
\[
J_M(\mu^\ast)\approx 0.
\]
This zero-flux condition is interpreted as the point at which the external trader is in balance with the internal market, and hence \(\mu^\ast\) serves as an estimate of the equilibrium price of the LOB. 

\subsection{Flux curves and equilibrium price}

\begin{figure}
    \centering
    \includegraphics[width=0.75\linewidth]{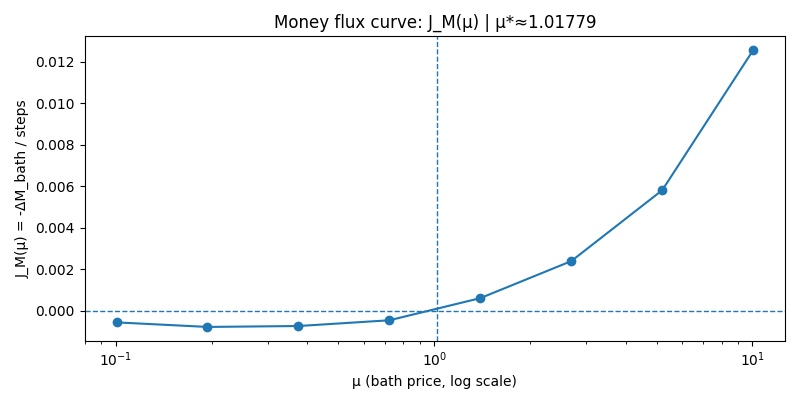}
    \caption{{Money flux $J_M(\mu)$ as a function of external trader price $\mu$ (log scale). The zero-crossing of the curve identifies the equilibrium price $\mu^* \approx 1.018$, and the midprice of the LOB was measured at $1.005$.}}
    \label{fig:flux curve}
\end{figure}

When the external trader trades with the LOB at fixed prices and the nett goods flux is measured over long runs, the function \(J_M(\mu)\) crosses zero close to the midprice measured directly from the book. As seen in Figure \ref{fig:flux curve}, the zero-flux estimate gave \(\mu^\ast = 1.018\), and we see a midprice of  \(1.005\). 

This agreement is close, with a $1.29\%$ difference between the measured equilibrium price and the actual midprice.  If the trader posts too low a price, the system buys from it, if it posts too high a price, the system sells to it, and there is an intermediate price at which the two tendencies balance. In this sense, the external trader experiment provides a useful operational probe of the internal pricing state of the LOB.

\begin{figure}
    \centering
    \includegraphics[width=0.75\linewidth]{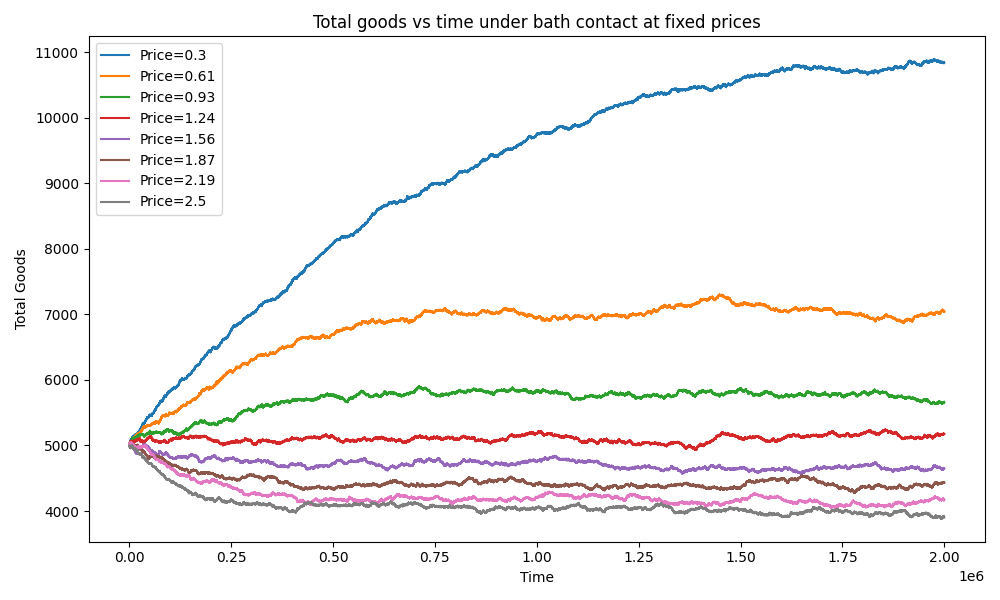}
    \caption{Total goods in the LOB as a function of time under bath contact at fixed prices $\mu$. Each curve corresponds to a different bath price. The system exhibits price-dependent steady states, with higher (lower) bath prices leading to lower (higher) total goods. The midprice of the LOB is approximately $1.28$.}
    \label{fig:placeholder}
\end{figure}

This experiment shows that an external trader can be used as a practical probe of the internal price of the limit order book. Measuring the sign of the net goods flux as a function of trader price yields a natural zero-flux estimate of the equilibrium price, and this estimate lies close to the directly observed midprice of the book.

\section{Entropy of the order book}

\subsection{Contact with a Cobb--Douglas economy}

To measure thermodynamic quantities of the limit-order book economy, we attach a small Cobb-Douglas (C--D) economy as a meter. The purpose of this construction is analogous to calorimetry in thermal physics. By placing the LOB in weak contact with a simple economy whose macroscopic relations are known, one can infer the effective value of money, the value of goods, and hence the economic temperature and good's price of the LOB. This follows the measurement program proposed in \cite{LMC1}, where a small C-D "ship'' economy is attached to a more complicated system and the relevant intensive quantities are read off from the ship after equilibration. 

\subsubsection{Meter construction}

The mainland economy is the heterogeneous LOB described above. The meter is a homogeneous Cobb--Douglas ship with utility
\[
U(m,g)=m^{\eta_{\mathrm{ship}}-1}g^{\alpha_{\mathrm{ship}}-1},
\]
with fixed exponents \(\alpha_{\mathrm{ship}}=\eta_{\mathrm{ship}}=5\) in the baseline runs. The ship contains \(N_{\mathrm{ship}}=50\) agents, each initialised with fixed amounts of money and goods. Within the ship, agents interact by a standard C--D redistribution rule; at each internal ship update, two ship agents are selected and split their pooled money and goods using Beta-distributed fractions determined by their Cobb--Douglas exponents. This ensures that the ship itself relaxes rapidly to its own internal equilibrium.

The order book and ship are first equilibrated independently. After this uncoupled phase, they are placed in weak contact. In the coupled phase, with a small, fixed probability of contact, \(P_{\mathrm{contact}}\), at each timestep, a mainland agent and a ship agent are selected and a small joint proposal is made:
\[
dm \sim \mathrm{Uniform}[-\varepsilon_m,\varepsilon_m], \qquad
dg \sim \mathrm{Uniform}[-\varepsilon_g,\varepsilon_g],
\]
with \(\varepsilon_m=\varepsilon_g=1\) in the runs reported here. The proposal updates the pair according to
\[
(m_a,g_a)\mapsto(m_a-dm,g_a-dg), \qquad
(m_s,g_s)\mapsto(m_s+dm,g_s+dg),
\]
and is accepted with a Metropolis--Hastings probability based on the product of the two agents' utilities. This is a small and symmetrical, weak-contact construction, where the amount of money and goods exchanged is kept small so that the contact acts as a probe rather than dominating the order book dynamics. 

For measurement of the mainland macrostate using the Cobb-Douglas economy as a true meter, we use a meter-only mode as proposed in \cite{LMC1}. In this mode, if a weak-contact proposal is accepted, the ship agent is updated but the mainland agent is restored immediately, so that the mainland macrostate remains fixed during the measurement phase. This means that the ship experiences the mainland as a reservoir, while the mainland is not itself perturbed by prolonged measurement. This is the economic analogue of using a small thermometer or calorimeter whose state changes during measurement, while the object being measured remains unchanged.

\subsubsection{Readings of temperature and price}

After a coupled measurement run, the ship inventories are averaged over a long terminal window. Let \(M_S(t)\) and \(G_S(t)\) denote the total money and goods on the ship, and let
\[
\overline{M}_S,\overline{G}_S
\]
denote their time averages over the final measurement window. The corresponding mean money and goods per ship agent are as follows.
\[
\bar m_S=\frac{\overline{M}_S}{N_{\mathrm{ship}}}, \qquad
\bar g_S=\frac{\overline{G}_S}{N_{\mathrm{ship}}}.
\]
Following derivations from \cite{CM}, we then define
\[
\beta=\frac{\eta_{\mathrm{ship}}}{\bar m_S}, \qquad
\nu=\frac{\alpha_{\mathrm{ship}}}{\bar g_S}.
\]
From these we derive the temperature and price as
\[
T=\frac{1}{\beta}, \qquad
\mu=\frac{\nu}{\beta}.
\]
Once the ship has weakly equilibrated with the mainland, its mean inventories encode the intensive quantities of the mainland state. 

It is important here to note the difference between extracting the price of the order book using the external trader technique compared to the Cobb-Douglas ship. The external trader measures price alone via a zero-flow condition; the bath price $\mu^*$ at which the order book neither buys nor sells goods on average serves as an estimate of the order book's internal equilibrium price. The trader has no internal dynamics, it offers prices and records the response, therefore returns no information about the system's temperature. Contrastingly, the Cobb-Douglas ship is a meter economy with its own internal dynamics that equilibrates jointly with the order book under weak contact. Its mean inventory per agent encodes both the temperature and the goods-value of the order book, with price $\mu$ recovered as a derived quantity. When both methods are applied to the same macrostate, their price estimates can be compared, and the agreement between them and the directly observed midprice provides a consistency check (refer to Figures \ref{fig:flux curve} and \ref{fig:midprice and mu}).

\subsection{Entropy construction}

Having obtained measurements of the intensive fields \(\beta(M,G)\) and \(\nu(M,G)\) using the Cobb--Douglas ship meter, we next test whether these measurements are consistent with the existence of an entropy function for the LOB economy. In thermal macroeconomics, entropy can be measured macroscopically through the differential relation:
\[
dS = \beta\, dM + \nu\, dG
\]
for reversible changes.

If \(\beta\) and \(\nu\) do arise from a genuine state function \(S(M,G)\), the measured field should be approximately integrable across macrostate space, meaning that the change in $S$ from integrating this relation from one $(M,G)$ to another is independent of the path chosen. This is the same calorimetric logic used in the entropy-measurement programme for simulated exchange economies, where one first measures the intensive quantities and then reconstructs entropy by testing path-independence of the integral and reporting the result. 

\subsection{Measurement grid}

We consider a grid of mainland macrostates obtained by scaling the baseline mainland endowments in money and goods. Specifically, if \(M_0\) and \(G_0\) denote the baseline totals, we define
\[
M = f_M M_0, \qquad G = f_G G_0,
\]
with \(f_M\) and \(f_G\) chosen from geometric grids. At each grid point, the mainland LOB is independently equilibrated, the C--D ship is independently equilibrated, and then the ship is weakly coupled to the mainland in the measurement mode described above. From the long-run ship averages we obtain empirical estimates of
\[
\beta(M,G), \qquad \nu(M,G).
\]
From these, derived temperature and price fields are given by
\[
T(M,G)=\frac{1}{\beta(M,G)}, \qquad \mu(M,G)=\frac{\nu(M,G)}{\beta(M,G)}.
\]

\subsection{Least-squares entropy fit}

To obtain a path-independent estimate, we can compute a least-squares entropy surface \(S_{\mathrm{LS}}(M,G)\). This follows the standard strategy in the entropy-measurement literature: instead of integrating along a single path, one fits a scalar field whose edge differences best match all measured edge integrals simultaneously. 

For each horizontal edge of the grid, we impose:
\[
S(M_{j+1},G_i)-S(M_j,G_i)\approx \bar\beta_{ij}\,\Delta M_j,
\]
and for each vertical edge,
\[
S(M_j,G_{i+1})-S(M_j,G_i)\approx \bar\nu_{ij}\,\Delta G_i.
\]
A gauge condition \(S(M_0,G_0)=0\) fixes the arbitrary additive constant in entropy. The unknown entropy values at the grid nodes are then determined by linear least squares.

The quality of fit is summarised by the ratio
\[
\frac{\mathrm{RSS}}{\mathrm{TSS}},
\]
where, if \(s\) denotes the vector of fitted entropy values at the grid nodes, \(A_{\mathrm{edges}}\) the linear edge-incidence matrix, and \(B_{\mathrm{edges}}\) the vector of measured edge increments, the residual vector is
\[
r = A_{\mathrm{edges}} s - B_{\mathrm{edges}}.
\]
The residual sum of squares is then
\[
\mathrm{RSS} = \sum_e r_e^2
= \|A_{\mathrm{edges}} s - b_{\mathrm{edges}}\|_2^2,
\]
while the total sum of squares is taken to be
\[
\mathrm{TSS} = \sum_e b_e^2
= \|b_{\mathrm{edges}}\|_2^2.
\]
Thus, RSS measures the extent to which the fitted entropy differences fail to match the measured edge integrals, while TSS sets the overall scale of those measured increments. A small RSS/TSS ratio means that the measured \((\beta,\nu)\) field is close to gradient form and therefore consistent with an entropy state function.

\subsection{Results}
\label{sec:entropy results}

\begin{figure}
    \centering
    \includegraphics[width=0.75\linewidth]{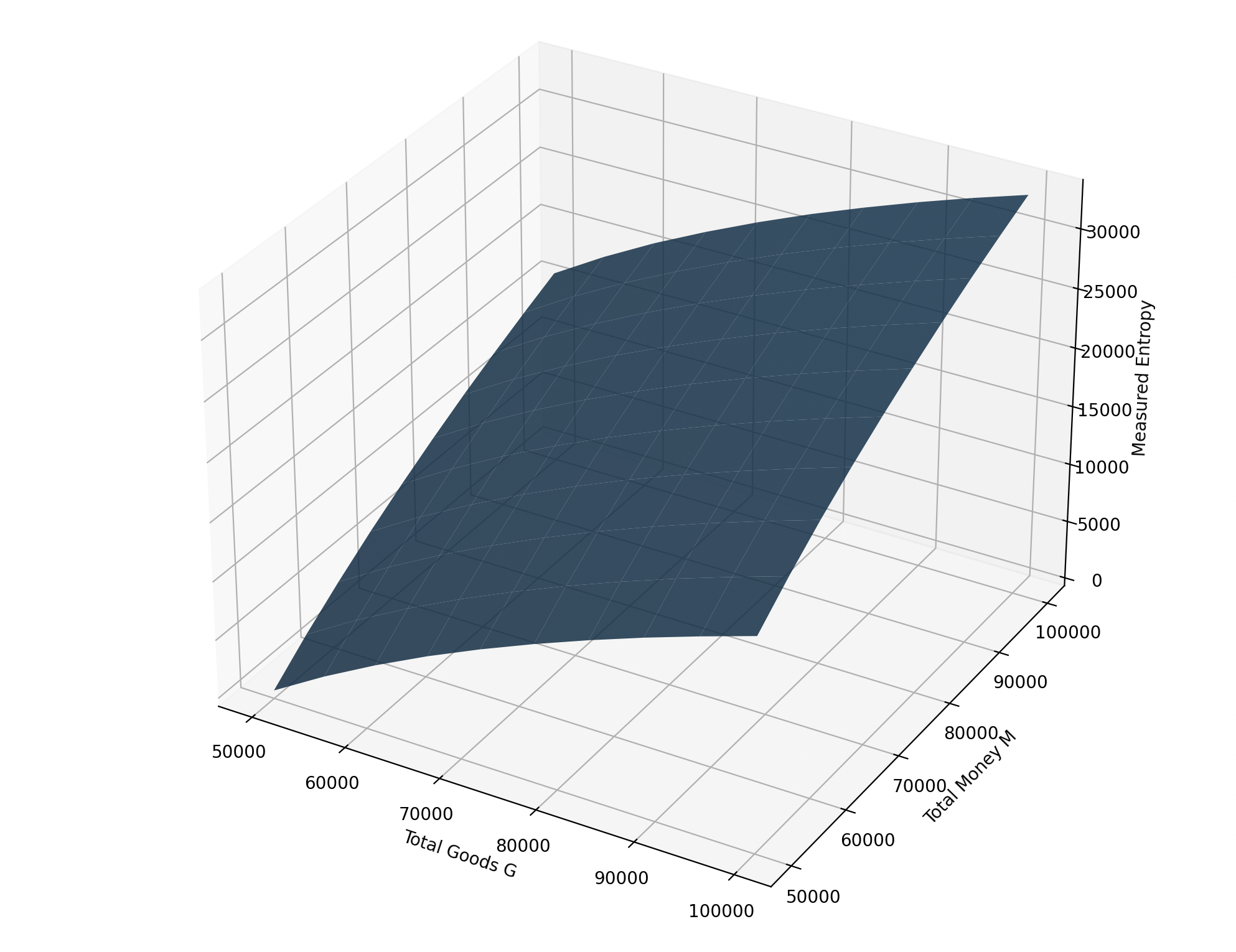}
    \caption{3D grid for the measured entropy of the LOB model against M and G, taking the average of three different runs for the same population of agents ($A_{sum} = 23874.7$, $B_{sum} = 25224.0$). We observe an RSS/TSS ratio of $4.58\cdot 10^{-5}$}.
    \label{fig:3D Entropy}
\end{figure}
\begin{figure}
    \centering
    \includegraphics[width=0.75\linewidth]{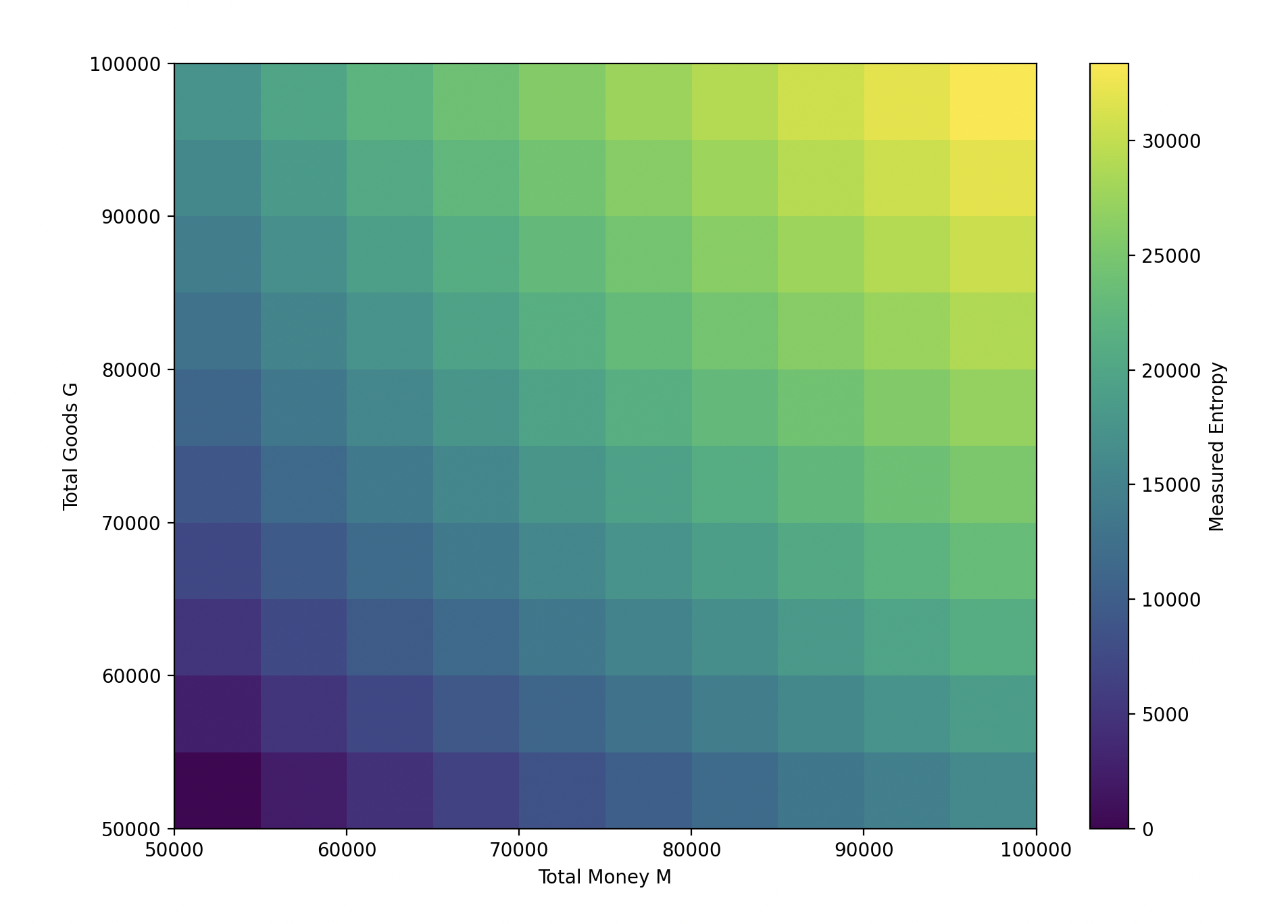}
    \caption{Heatmap for the measured entropy of the LOB model against M and G, taking the average of three different runs for the same population of agents ($A_{sum} = 23874.7$, $B_{sum} = 25224.0$). We observe an RSS/TSS ratio of $4.58\cdot 10^{-5}$}.
    \label{fig:2D entropy}
\end{figure}
\begin{figure}
    \centering
    \includegraphics[width=0.75\linewidth]{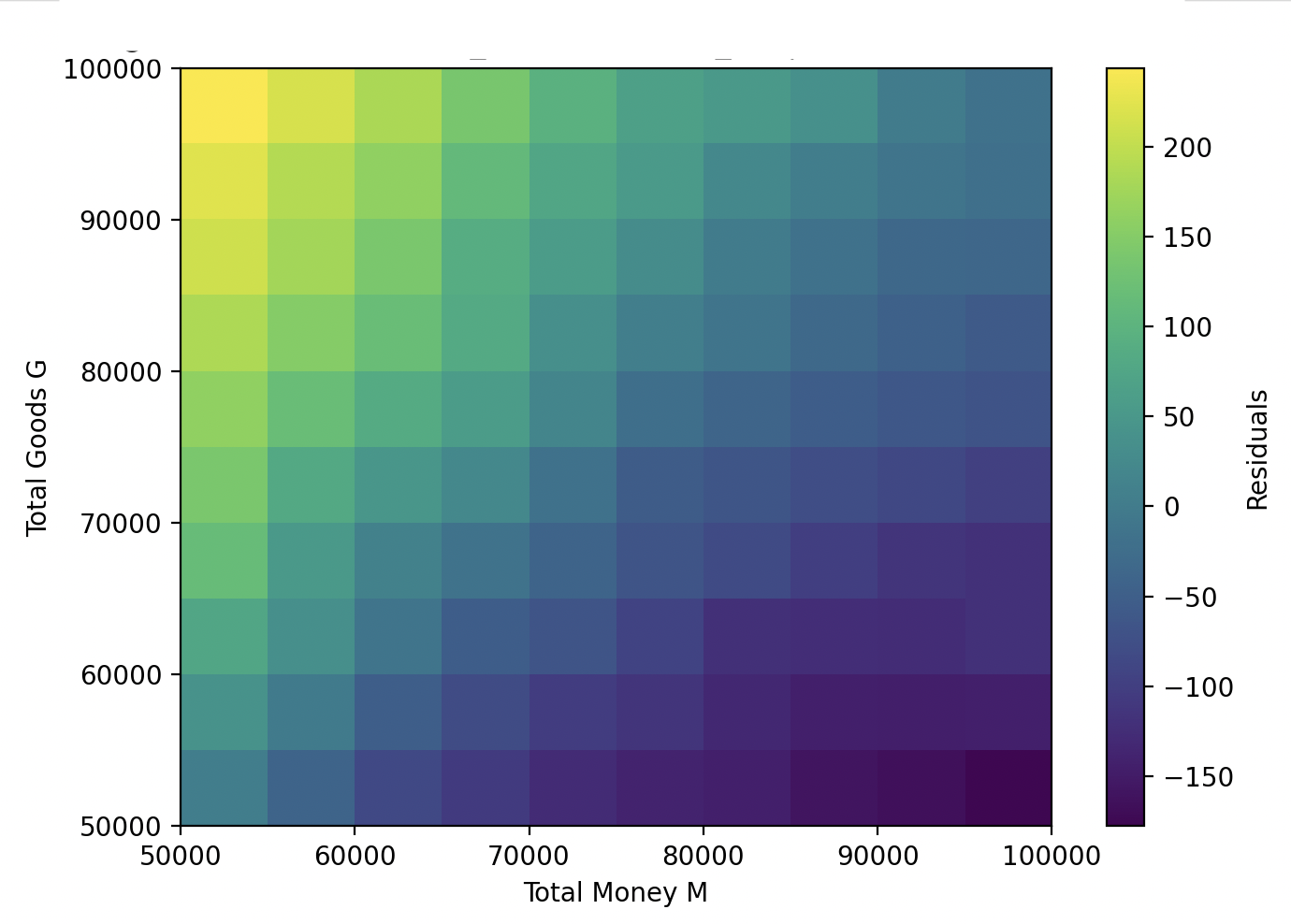}
    \caption{Heatmap depicting the residuals between heterogeneous Cobb-Douglas entropy and measured order book entropy. Largest deviations occur at high $M$, low $G$ and vice versa. RSS/TSS was measured to be $1.88\cdot 10^{-4}$}
    \label{fig:placeholder}
\end{figure}

\begin{figure}
    \centering
    \includegraphics[width=0.75\linewidth]{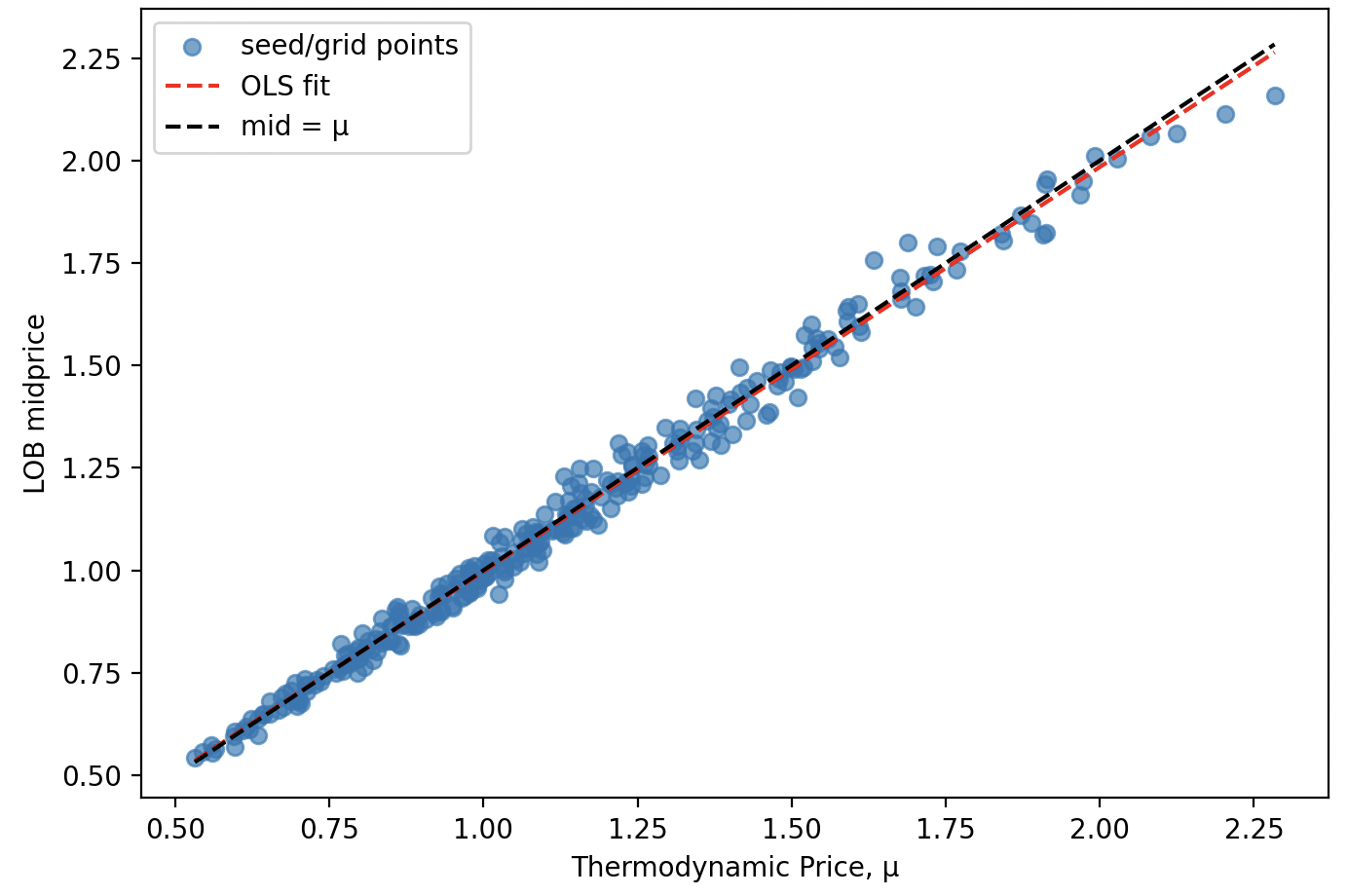}
    \caption{Regression plot of the $\mu$ vs midprice across all three independent entropy measurements. We observe an $R^2$ value of 0.9897 and a gradient of 0.987.}
    \label{fig:midprice and mu}
\end{figure}

The measured \(\beta(M,G)\) and \(\nu(M,G)\) fields yield smooth derived surfaces for \(T(M,G)\) and \(\mu(M,G)\). Integrating these fields using the least-squares reconstruction procedure produces a smooth entropy surface $S_{LS}(M,G)$. Across the samples macrostate grid, the reconstruction yielded low residual error, with $RSS/TSS$ ratios of small orders, on the order of $4.58 \cdot 10^{-5}$. This provides strong numerical evidence for the existence of an entropy state function for the order book economy. Refer to Figures \ref{fig:3D Entropy} and \ref{fig:2D entropy}.

Unlike many of the reversible exchange models considered in previous thermal macroeconomics work, the order book dynamics studied here  are not known to satisfy the axioms. Nonetheless, the measured intensive fields satisfy, to a good approximation, the integrability conditions required for entropy reconstruction. This suggests that our model of order-book dynamics is sufficient for the emergence of a thermodynamic-style macroscopic description. 

A further test was carried out by comparing the reconstructed entropy surface against the entropy predicted by treating the population as a heterogeneous Cobb-Douglas economy. For agents with exponents $(\eta_{i}, \alpha_{i})$, this takes the form:
\[
S_{CD}(M,G) = A_{sum}\log(M) + B_{sum}\log(G) + const.,
\]
where
\[
A_{sum} = (\sum_{i}\eta_i),
\]
\[
B_{sum} = (\sum_{i}\alpha_i).
\]
The reconstructed entropy surface was found to be well-approximated by this heterogeneous Cobb-Douglas form. Linear regression of $S_{LS}$ against $S_{CD}$ yielded an RSS/TSS value of $1.88\cdot10^{-4}$. The reconstructed entropy is therefore linearly related to the heterogeneous Cobb-Douglas prediction to within a few percent across the explored macrostate range. 

The residual structure is not purely random. Systematic deviations appear near the corners of the macrostate grid, corresponding to states with strong imbalance between total money and goods. The residual field varies smoothly across the $(M,G)$ plane, suggesting that the dominant thermodynamic structure is Cobb-Douglas-like, but with higher-order corrections induced by order book microstructure. These results indicate that although the order book dynamics are microscopically distinct from the reversible exchange models for which Cobb-Douglas entropy was originally derived, the macroscopic entropy realised by the system remains close to the heterogeneous Cobb-Douglas prediction. 

Additionally, we also carried out a regression of the measured $\mu$ of the order book against its measured midprice, yielding an $R^2$ value of 0.9897, and a gradient of 0.987. The persistence of close $\mu$-midprice agreement even at the extreme macrostates suggests that the structured residuals are unlikely to arise solely from insufficient equilibration. 

We have previously shown that the stationary distribution of agent holdings in the order book economy is not identical to the heterogeneous Cobb-Douglas stationary distribution at the microscopic level. The approximate rather than exact agreement observed here with regards to entropy is therefore physically reasonable. 

Overall, the existence of an approximately integrable entropy function, together with its close quantitative agreement with a heterogeneous Cobb–Douglas prediction, suggests that the static thermodynamic structure of the framework remains largely intact even when the microscopic dynamics depart significantly from reversible exchange models. The order book economy therefore admits a well-defined approximate thermodynamic description despite lacking known equilibrium microdynamics.

\section{Money-only contact}

A key notion in thermal macroeconomics is \emph{financial contact}, where two economies are placed in contact so that only money may flow between them, while goods do not. In thermal macroeconomics, money-only contact plays the role of thermal contact in ordinary thermodynamics, with the theory predicting that nett money should flow from hotter to colder economies until temperatures equalise. The purpose of this experiment is to test how this prediction behaves in an order-book setting. 

\subsection{Construction of the join}

We consider two independently equilibrated order book economies, labelled \(A\) and \(B\). Once contact is turned on, agents may evaluate and route actions to either book. The difference from full trading contact lies in how foreign trades are settled.

Each agent is a \emph{principal}, and has an \textit{affiliate} in the other economy. To implement a financial contact mechanism, we incorporate the following logic. If a principal agent trades in their home venue, the agent trades both money and goods, as usual. However, if a principal (\textit{Principal A}) trades with a principal from the other economy (\textit{Principal B}), the money is transferred between them, but the goods are settled using the principal A's affiliate in the other economy. More specifically, if \textit{Principal A} posts a bid into \textit{Economy B} matched by \textit{Principal B},

\begin{itemize}
\item \textit{Principal A }will send money to \textit{Principal B}, and
\item the good is transferred from \textit{Principal B} to \textit{Principal A}'s affiliate.
\end{itemize}

Similarly, if \textit{Principal A} posts an ask into \textit{Economy B} matched by \textit{Principal B},
\begin{itemize}
\item \textit{Principal B} will send money to \textit{Principal A}, and
\item the good is transferred from \textit{Principal A}'s affiliate to \textit{Principal B}.
\end{itemize}

In the implementation used here, each principal in book \(A\) is assigned an affiliate in book \(B\), and vice versa. This mechanism ensures goods do not flow between economies, and has the economical interpretation of principals being able to trade in the foreign market where the physical good exchanged there is supplied or received by its local affiliate rather than by the principal itself.

\subsection{Action selection under money-only contact}

For the action-sampling stage post-contact, the action-set for an agent posting into the foreign economy takes into account their affiliate's utility change of the action too. More explicitly, for an agent evaluating the weight $w(a)$ of action $a$ in the foreign economy, the weight function would be the following:
\begin{equation}
w(a) = x_{\text{fill}}(a)\cdot\exp\bigl(\Delta \log U_{principal}(a)\bigr)\cdot\exp\bigl(\Delta \log U_{affiliate}(a)\bigr),
\end{equation}
or equivalently, 
\begin{equation}
w(a) = x_{\text{fill}}(a)\cdot\exp\bigl(\Delta \log U_{principal}(a) + \Delta \log U_{affiliate}(a)\bigr).
\end{equation}

$U_{principal}$ and $U_{affiliate}$ are the agent's and its affiliate's utility changes after the action $a$ respectively, and $x_{fill}$ would be calculated using the foreign book.  This formula as it ensures utilities of principal and affiliate are multiplicative, so an action is only strongly favoured if the combined principal-affiliate change is good.

\subsection{Results}

We investigate four configurations of money-only contact between two order book economies. In all four configurations, the population of agents in Economy A is the same as the population in Economy B to ensure only the effects of aggregate quantity changes is explored rather than differences in their numbers or preferences. 

\subsubsection{Equal order books (same $M$ and $G$)}

\begin{figure}
    \centering
    \includegraphics[width=0.75\linewidth]{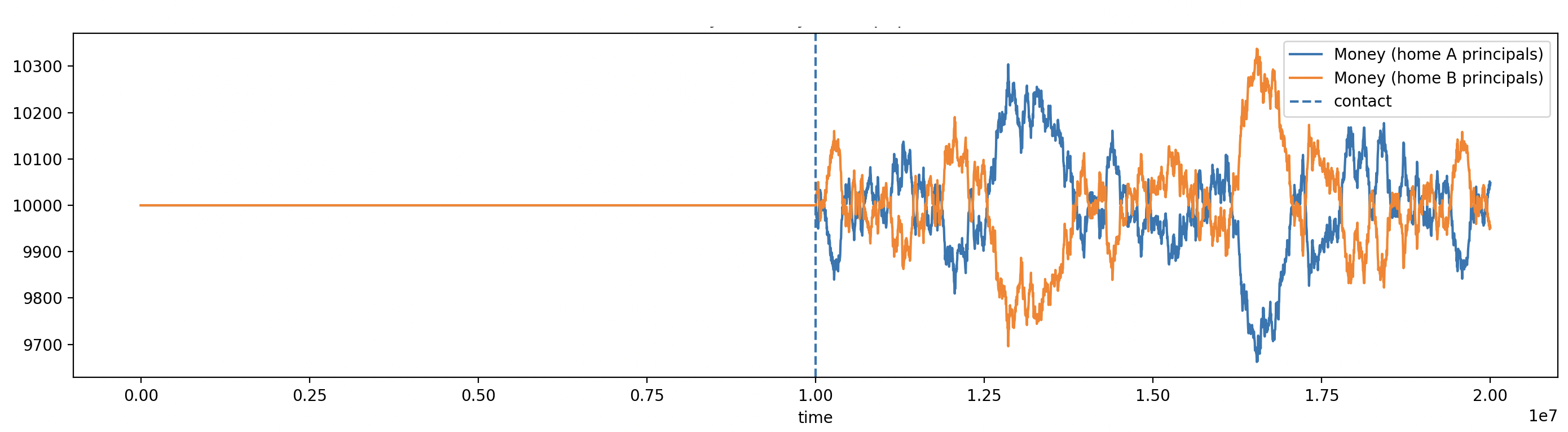}
    \caption{Time evolution of M for LOBs A and B, placed in financial contact. Both LOBs initialised with N = 100, M = 10,000, G = 10,000.  }
    \label{fig:money only}
\end{figure}
\begin{figure}
    \centering
    \includegraphics[width=0.75\linewidth]{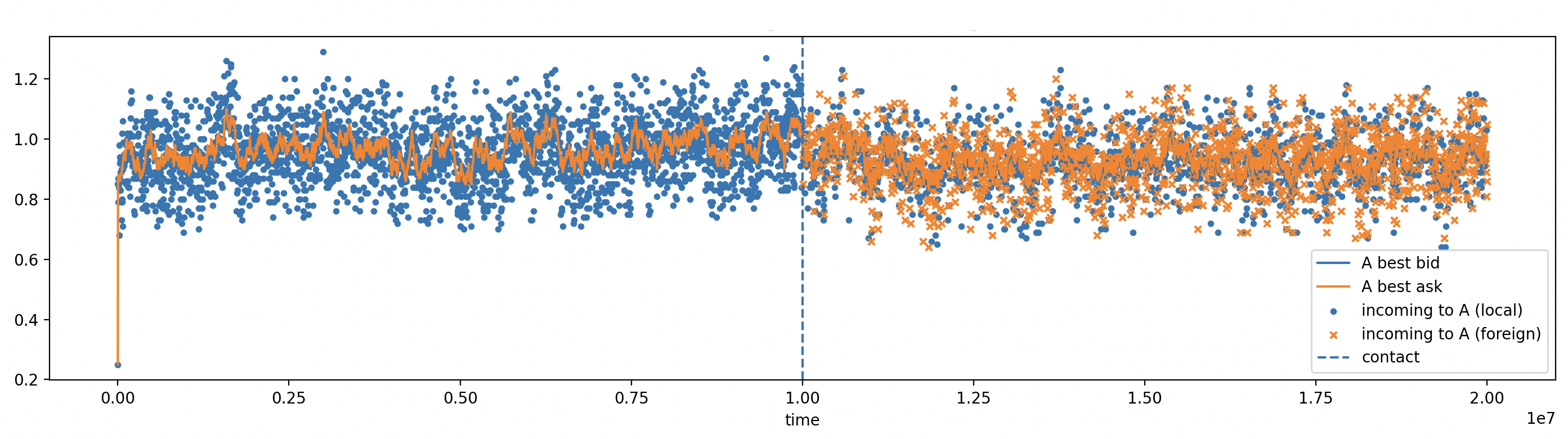}
    \caption{Time evolution of the spread of LOB A against price, when LOBs A and B are placed in financial contact. Both LOBs initialised with N = 100, M = 10,000, G = 10,000.}
    \label{fig:money only spread}
\end{figure}
\begin{figure}
    \centering
    \includegraphics[width=0.75\linewidth]{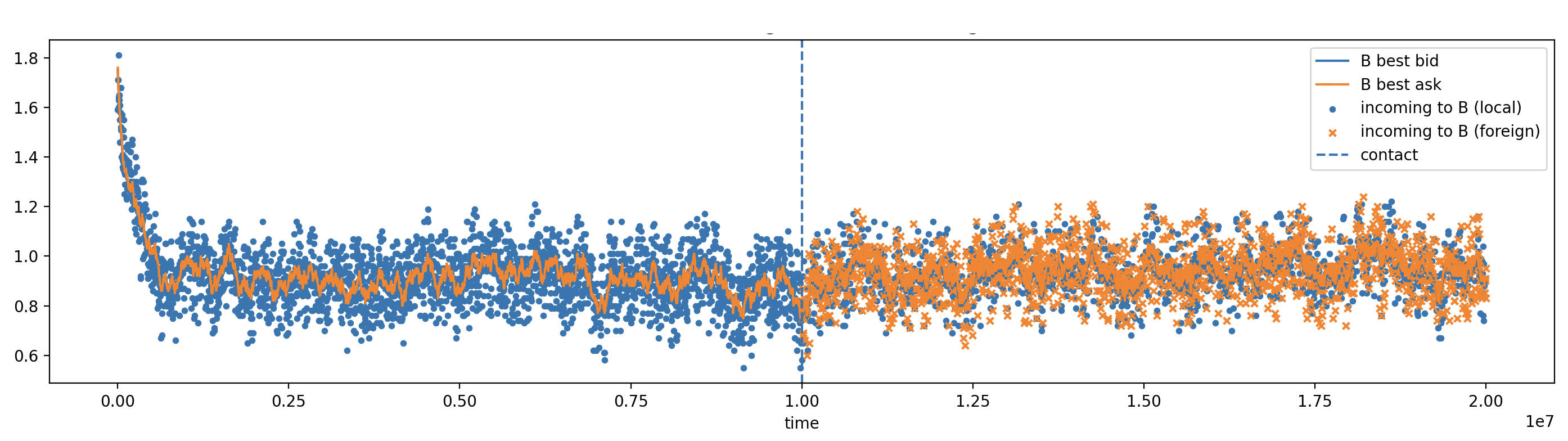}
    \caption{Time evolution of the spread of LOB B against price, when LOBs A and B are placed in financial contact. Both LOBs initialised with N = 100, M = 10,000, G = 10,000}
    \label{fig:money only spread 2}
\end{figure}

When both economies are initialised with identical total money and goods, we observe in Figure \ref{fig:money only} that the money totals of each population fluctuate around their initial equilibria, and the midprices for both economies remains stable after contact (refer to Figures \ref{fig:money only spread} and \ref{fig:money only spread 2}. This stays consistent with the predictions of TM; since the money totals (i.e. temperatures) of both economies are the same before contact, no nett flow of money is observed.

\subsubsection{Order book A has higher \textit{M}}
\begin{figure}
    \centering
    \includegraphics[width=0.75\linewidth]{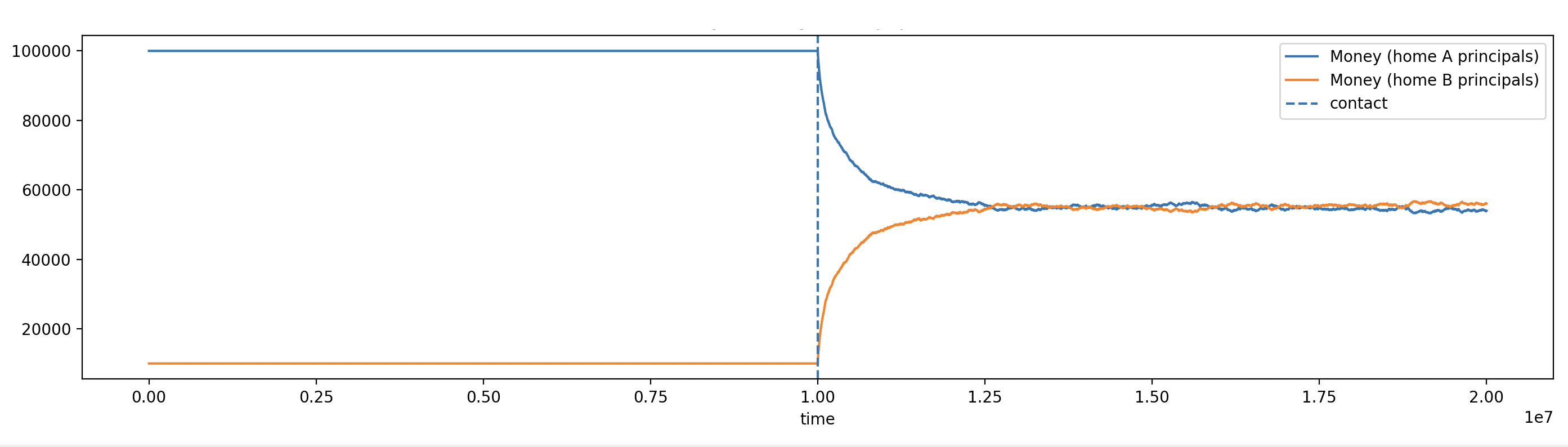}
    \caption{Time evolution of M for LOBs A and B, placed in financial contact. LOB A initialised with N = 100, M = 100,000, G = 10,000, and LOB B initialised with N = 100, M = 10,000, G = 10,000.}
    \label{fig:money only higher M}
\end{figure}
\begin{figure}
    \centering
    \includegraphics[width=0.75\linewidth]{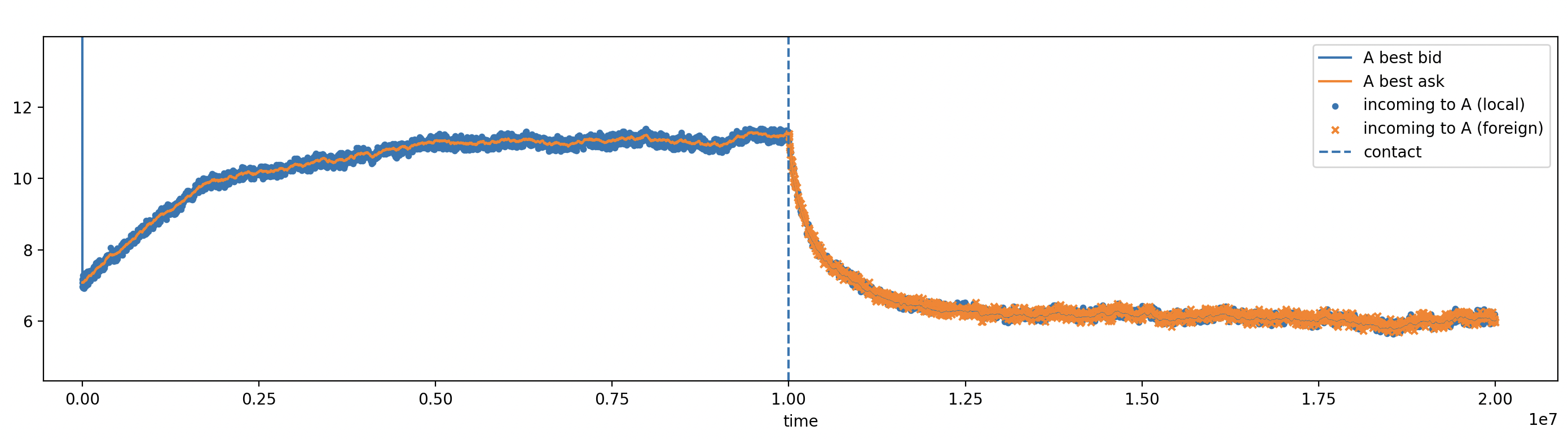}
    \caption{Time evolution of the spread of LOB A, when LOBs A and B are placed in financial contact. LOB A initialised with N = 100, M = 100,000, G = 10,000, and LOB B initialised with N = 100, M = 10,000, G = 10,000.}
    \label{fig:money only higher M spread 1}
\end{figure}

\begin{figure}
    \centering
    \includegraphics[width=0.75\linewidth]{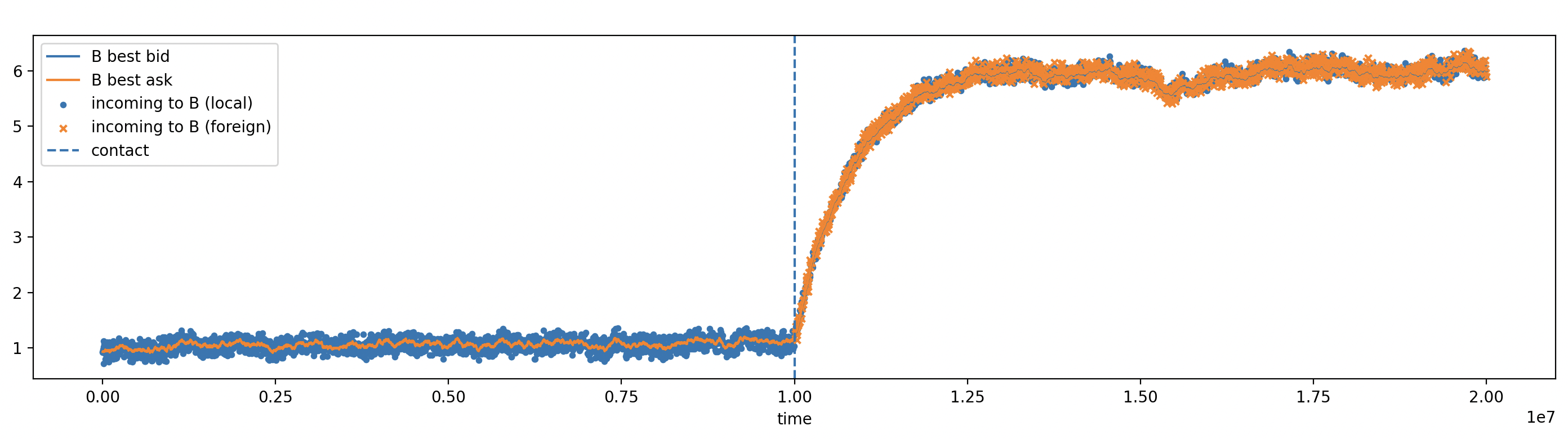}
    \caption{Time evolution of the spread of LOB B, when LOBs A and B are placed in financial contact. LOB A initialised with N = 100, M = 100,000, G = 10,000, and LOB B initialised with N = 100, M = 10,000, G = 10,000}
    \label{fig:money only higher M spread 2}
\end{figure}

In the second configuration, \textit{Economy A} is initialised with higher money (1000 units per agent) holdings than \textit{Economy B} (100 units per agent), while goods are equal across both economies. This corresponds to a difference in both economic temperature and equilibrium prices between the two order books.

We observe that there is a nett transfer of money from the money-abundant book (\textit{Economy A}) to the money-poor book (\textit{Economy B}), and the two economies converge toward a common total in money, as seen in Figure \ref{fig:money only higher M}.  This is again consistent with the predictions of TM. Price dynamics are also coupled, with both books adjusting as cross-economy routing allows agents to exploit price differences. Refer to Figures \ref{fig:money only higher M spread 1} and \ref{fig:money only higher M spread 2}.

This behaviour is consistent with economic intuition; agents in the money-abundant economy have a higher marginal propensity to spend, while agents in the money-poor economy have a stronger incentive to accept trades that increase their monetary holdings. Even though goods are not exchanged across economies, the monetary imbalance alone is sufficient to drive equilibration.

\subsubsection{Order book A has proportionally higher \textit{M} and \textit{G}}

\begin{figure}
    \centering
    \includegraphics[width=0.75\linewidth]{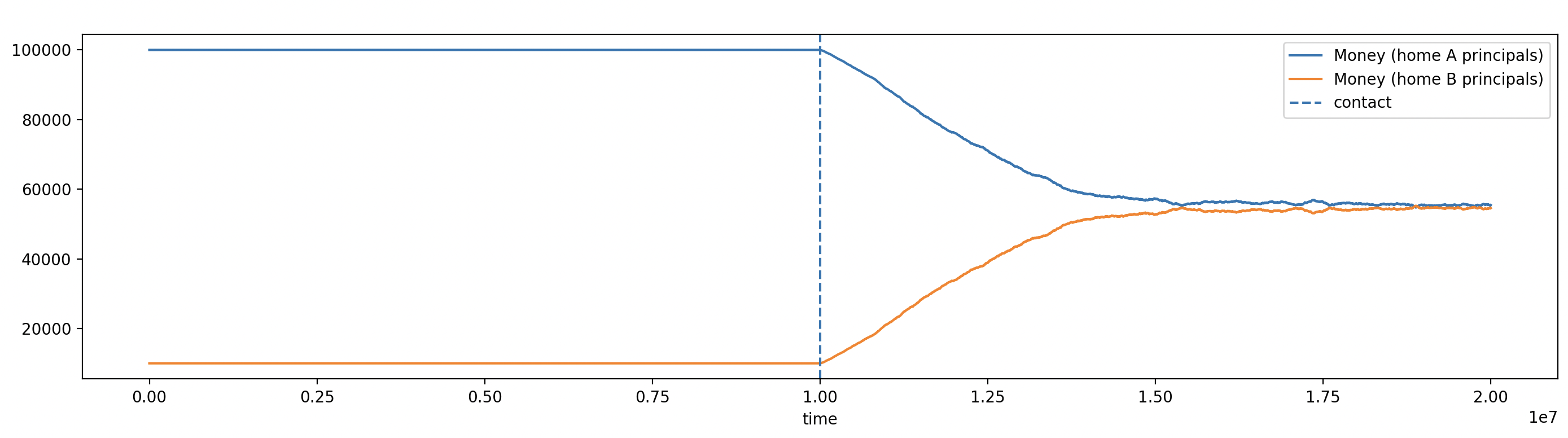}
    \caption{Time evolution of M for LOBs A and B, placed in financial contact. LOB A initialised with N = 100, M = 100,000, G = 100,000, and LOB B initialised with N = 100, M = 10,000, G = 10,000.}
    \label{fig:money only higher M,G}
\end{figure}
\begin{figure}
    \centering
    \includegraphics[width=0.75\linewidth]{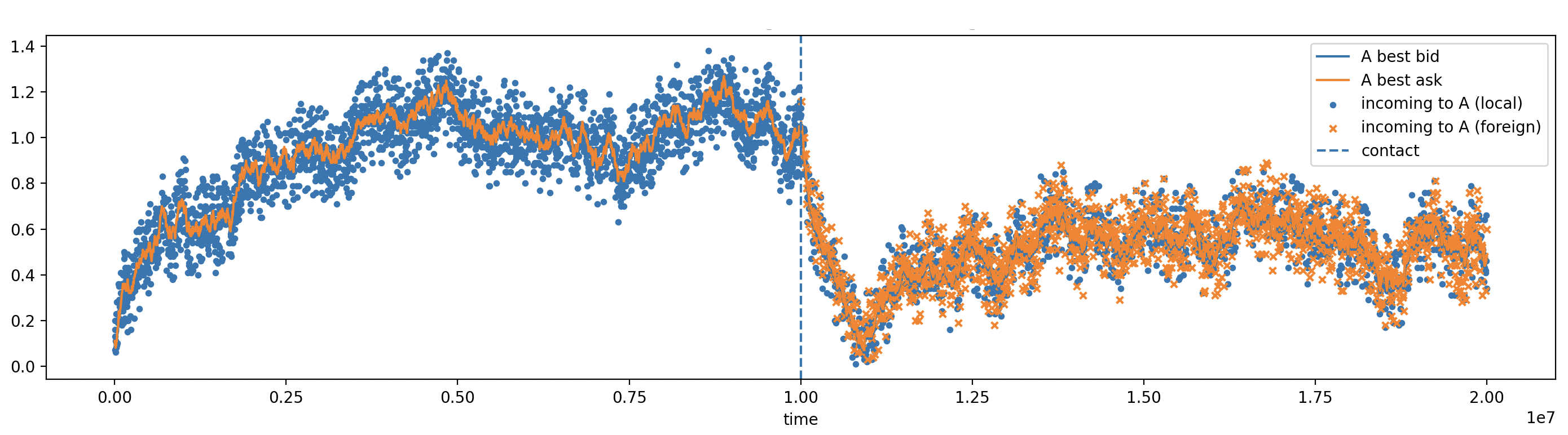}
    \caption{Time evolution of the spread of LOB A against price, when LOBs A and B are placed in financial contact. LOB A initialised with N = 100, M = 100,000, G = 100,000, and LOB B initialised with N = 100, M = 10,000, G = 10,000.}
    \label{fig:money only higher M,G, spread 1}
\end{figure}

\begin{figure}
    \centering
    \includegraphics[width=0.75\linewidth]{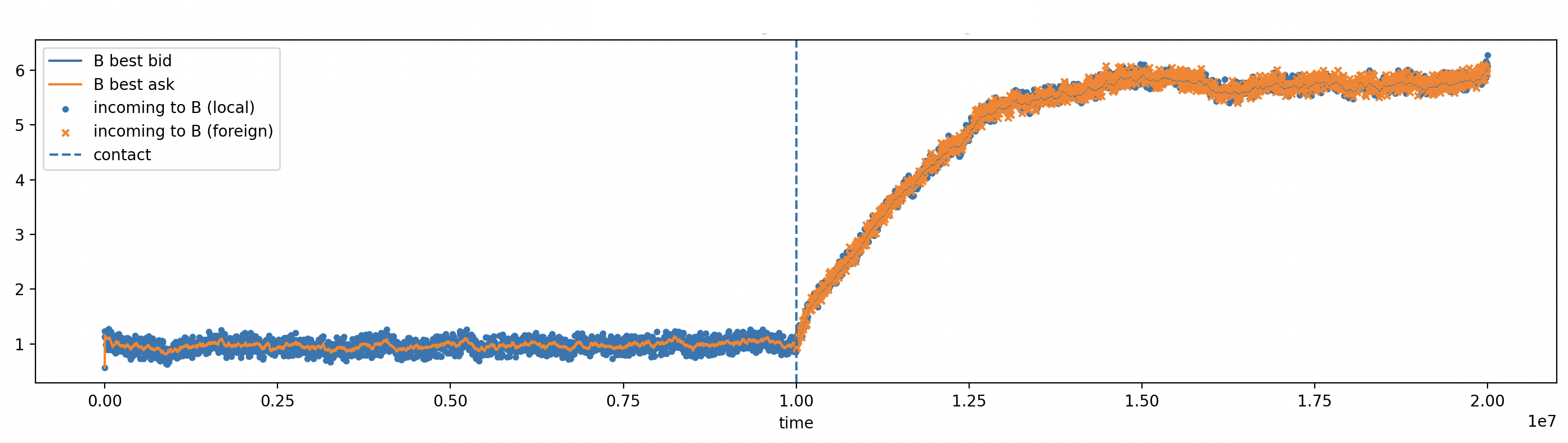}
    \caption{Time evolution of the spread of LOB B against price, when LOBs A and B are placed in financial contact. LOB A initialised with N = 100, M = 100,000, G = 100,000, and LOB B initialised with N = 100, M = 10,000, G = 10,000.}
    \label{fig:money only higher M,G, spread 2}
\end{figure}

In this configuration, order book A is endowed with proportionally higher money and goods (each agent in order book A has 10 times the money and goods of order book B), such that the indifference price is approximately equal across both economies, but their economic temperatures are different.

This scenario is particularly interesting because there is no significant initial price discrepancy between the two books. Nevertheless, once financial contact is established, the total money holdings of the two economies converge towards a common value, as shown in Figure \ref{fig:money only higher M,G}. The equilibration of money occurs despite the absence of a strong pre-contact price difference, suggesting that differences in economic temperature alone are sufficient to drive net monetary flows between the two systems.

The mechanism is a consequence of the asymmetric scale of holdings combined with the structure of the joint utility weight. The four foreign trades available under money-only contact have the following effects:

\begin{itemize}
\item \textit{Principal A }bids in \textit{Economy B}. \textit{Principal A} loses money, \textit{Principal A}'s affiliate (in \textit{Economy B}) gains goods.
\item \textit{Principal A }asks in \textit{Economy B}. \textit{Principal A} gains money, \textit{Principal A}'s affiliate (in \textit{Economy B}) loses goods.
\item \textit{Principal B} bids in \textit{Economy A}. \textit{Principal B} loses money, \textit{Principal B}'s affiliate (in \textit{Economy A}) gains goods.
\item \textit{Principal B} asks in \textit{Economy A}. \textit{Principal B} gains money, \textit{Principal B}'s affiliate (in \textit{Economy A}) loses goods.
\end{itemize}

Under the joint utility weighting, the total change in utility considered a sum of the principal's change in utility and the affiliate's change in utility. Due to the agents in \textit{Economy B} having less endowments of both money and goods, a single-unit change in either causes a larger change in utility for these agents compared to their affiliate in \textit{Economy A}. Therefore, the actions having the highest weightings would correspond to actions positively impacting Economy B's agents, which are either A's bids into B or B's asks into A. This asymmetry corresponds to a nett flow of money from \textit{Economy A} into \textit{Economy B}.

We must also analyse the effects of the post-contact behaviour in this setting on the midprices. Although both books begin at the same indifference price, their midprices diverge after contact. B's midprice rises markedly while A's falls slightly, and the two do not subsequently converge (refer to Figures \ref{fig:money only higher M,G, spread 1} and \ref{fig:money only higher M,G, spread 2}). 

The mechanism is straightforward once the monetary flow is understood. Goods cannot move between books under financial contact, so $G_A$ and $G_B$ remain at their pre-contact values. Since money flows from Economy A to B, $M_A $ falls whereas $M_B$ rises. Each book's indifference price therefore changes, as this is set by the per-agent ratio of money to goods. After the monetary flow, A's indifference price has fallen and B's has risen. The midprices in each book follow.

\subsubsection{Order book A has higher \textit{G}}

\begin{figure}
    \centering
    \includegraphics[width=0.75\linewidth]{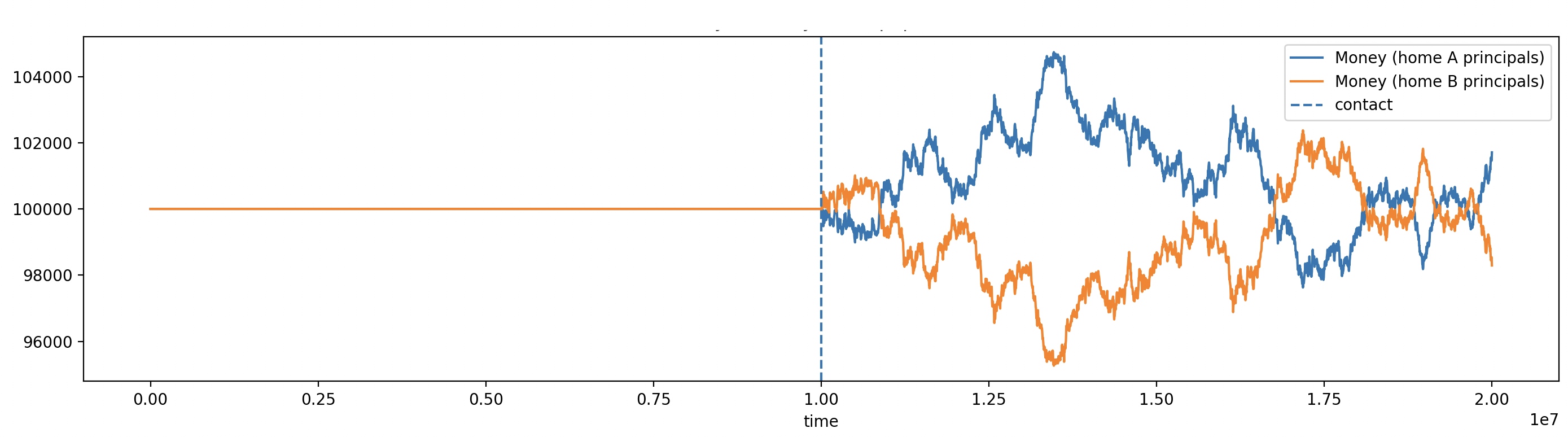}
    \caption{Time evolution of M for LOBs A and B, placed in financial contact. LOB A initialised with N = 100, M = 100,000, G = 100,000, and LOB B initialised with N = 100, M = 100,000, G = 10,000.}
    \label{fig:money only higher G}
\end{figure}

\begin{figure}
    \centering
    \includegraphics[width=0.75\linewidth]{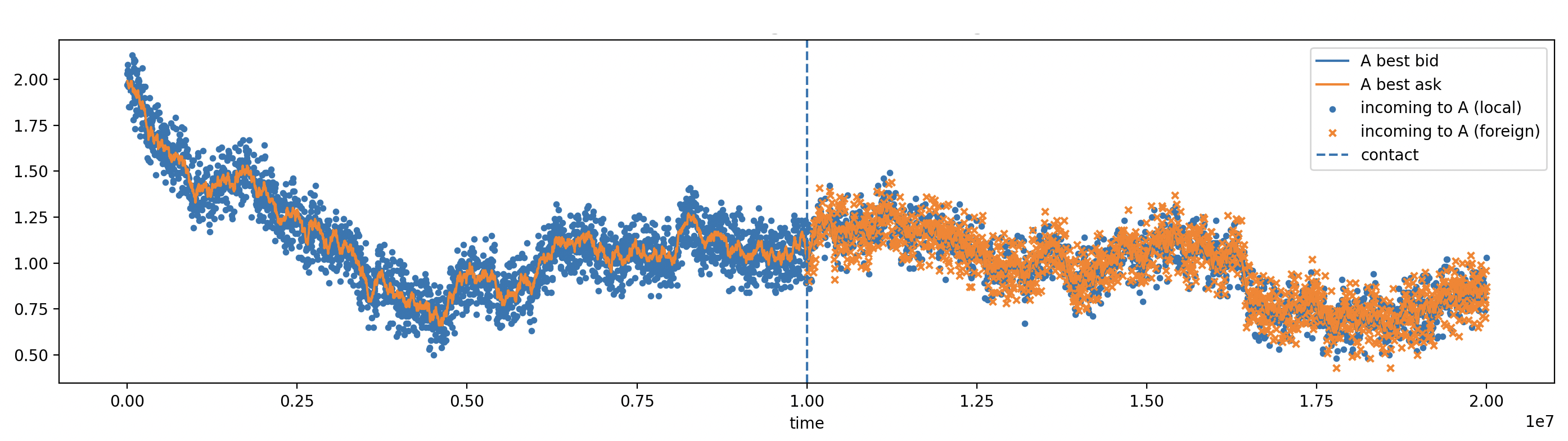}
    \caption{Time evolution of the spread of LOB A against price, when LOB A and LOB B are placed in financial contact. LOB A initialised with N = 100, M = 100,000, G = 100,000, and LOB B initialised with N = 100, M = 100,000, G = 10,000.}
    \label{fig:money only higher G spread 1}
\end{figure}

\begin{figure}
    \centering
    \includegraphics[width=0.75\linewidth]{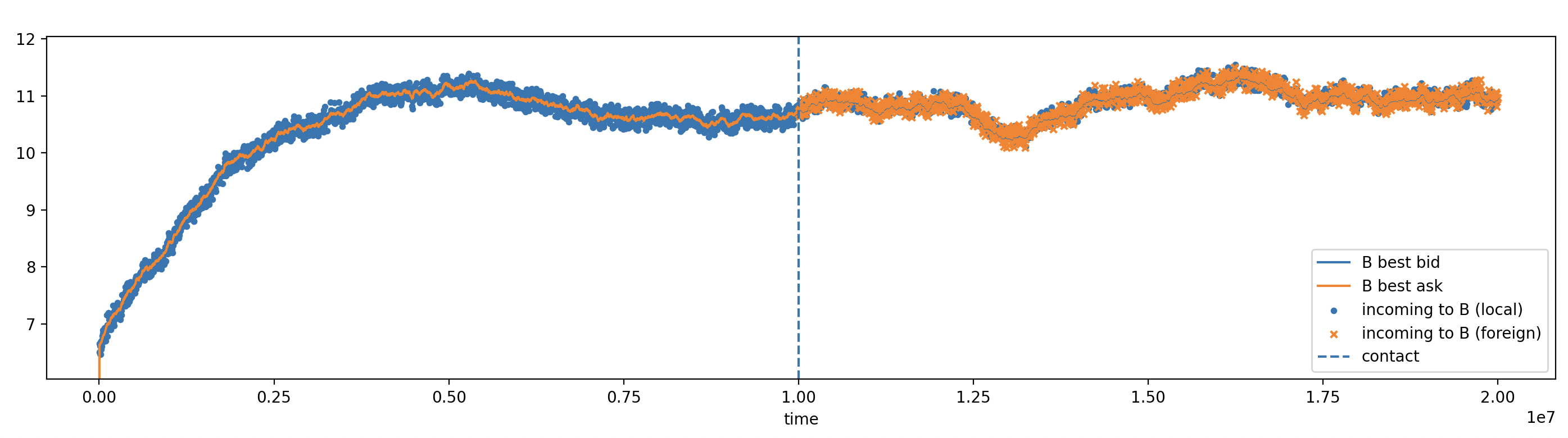}
    \caption{Time evolution of the spread of LOB B against price, when LOB A and LOB B are placed in financial contact. LOB A initialised with N = 100, M = 100,000, G = 100,000, and LOB B initialised with N = 100, M = 100,000, G = 10,000.}
    \label{fig:money only higher M,G spread 2}
\end{figure}

In the final configuration, order book A is endowed with the same amount of money as order book B, but the latter has a smaller quantity of total goods. This corresponds to the case where their economic temperatures are equal, but have different equilibrium prices.

In this setting, we again see the money holdings of the two order books fluctuating around their current holdings, and there are only little changes observed in both books' midprices before they settle.

This absence of flow can be understood analytically by decomposing the joint utility change for each of the four cross-book trade types available under financial contact. A more detailed derivation is present in \ref{sec:appendixA}, where it is shown that when per-agent money holdings are matched, the bias for each trade reduces to a factor involving only the ratio of money-exponents between the principal and the affiliate. For independently drawn exponent populations, the bias is non-zero in expectation, but is diluted by the non-linear action selection and local counterparty matching. In our simulations, this manifests as small monetary drifts whose direction varies between independent realisations, with no consistent nett flow of money observed.

\subsection{Discussion}

Across the four configurations of money-only contact tested above, a coherent picture supporting the predictions of thermal macroeconomics emerges. The key observations may be summarised as follows.

In the first configuration, with both books initialised to identical macrostates, no systematic net monetary flow is observed post-contact. This is the expected behaviour, as temperatures and prices are matched, and there is no driving force for equilibration in either direction.

In the second configuration, where book A is endowed with substantially more money than book B at matched per-agent goods, net monetary flow is observed from A to B. This corresponds to monetary flow from the hotter to the colder book, in agreement with the thermal macroeconomic prediction that financial contact equalises temperatures. The associated midprice changes are a direct consequence of the equation of state; because goods cannot flow under financial contact, any change in per-book money totals produces changes in the books'  midprices. 

In the third configuration, with books sharing the same midprice but differing in temperature, we again see nett money flow from the hotter to colder book, consistent with the thermal macroeconomic prediction. In this setting, monetary flows are driven due to the action weighting taking into consideration both the utility of the principal and its affiliate, favouring actions where the combined principal-affiliate utility changes are positive.

In the fourth configuration, books are endowed to share the same per-agent money holdings but different goods totals, such that temperatures coincide pre-contact while their midprices are different. The simulations show no systematic monetary flow despite the substantial price asymmetry. The absence of flow at matched temperatures, even with mismatched prices, supports the interpretation that temperature drives equilibration under financial contact.

These results revise the picture suggested by earlier analyses of price-mediated economies. It was observed in \cite{LMC2} that economies of price-sensitive agents admit no money-only trades when placed in financial contact, since pure money transfers correspond to an undefined or infinite indifference price; this was interpreted as a partial breakdown of thermal-macroeconomic equilibration. Our results indicate that, in the order book setting with a joint-utility weighting that accounts for both principal and affiliate utility changes, monetary flow under financial contact is restored and aligns with the standard thermodynamic prediction. The order book economy reproduces the thermal macroeconomic prediction even though its underlying dynamics are not detailed-balanced and admit no closed-form stationary distribution.

It should be caveated that financial contact in the order book setting has been implemented here through a specific affiliate-based settlement mechanism, in which goods cannot cross book boundaries but are instead held in proxy by a local agent. Alternative implementations may give quantitatively different dynamics, and a systematic study of how the equilibration behaviour depends on the implementation of contact is left for future work. 

Taken together, the results indicate that the thermodynamic structure of thermal macroeconomics extends to the order book setting under a suitably constructed contact mechanism.

\section{Conclusion}

This paper has tested whether the predictions of thermal macroeconomics extend to order-book economies. The order-book setting is significant for the framework for several reasons; exchange occurs only at prices quoted by agents, the proposal kernel admits no known closed-form stationary distribution, and this model requires agents to act on a discrete price grid.  It is also significant for reality, in that a lot of real-world exchange is mediated via order-books.

The results separate into clean static findings, and a more nuanced dynamic finding. Despite the absence of detailed balance, the order book economy relaxes to a statistically stationary regime for its market observables, and its equilibrium price can be recovered operationally either by coupling to an external trader or by reading the price off a Cobb–Douglas meter economy. The intensive variables $\beta$ and $\nu$ measured through the meter yield an approximately integrable entropy surface, with RSS/TSS on the order of $10^{-5}$, and the reconstructed entropy is well-approximated by the heterogeneous Cobb–Douglas form, up to small structured residuals at the corners of the macrostate grid. This suggests that the static thermodynamic structure of the framework is robust to the move away from reversible exchange dynamics, and that a thermodynamic-style macroscopic description is available even when the underlying microdynamics depart from those whence entropy was originally derived.

On the dynamic side, the framework's prediction that contact between economies drives equilibration of intensive variables holds in a limited form. Under full trading contact, agents exploit cross-book price differences rapidly and the system converges to a common midprice, while redistribution of conserved quantities is a secondary outcome of price alignment, rather than its driver. However, for the financial contact predictions, we see that the predictions of TM hold for the cases tested. For the constructed contact, money flow is governed by temperature differences, and changes to midprices are consequent to the flows of money between the economies.

The differing initialisations results of Section 3 also indicate that the order-book economy does not satisfy the TM axioms in their original form, as convergence to a unique stationary distribution given conserved totals fails when subgroups are scaled proportionally in money and goods. The emergence of a macroscopic entropy structure nonetheless suggests that the theory may apply more generally than the strict axiomatic conditions require.

Several directions are left open for future work. There might be a more natural variant of the financial-contact mechanism we adopted.  Other forms of $x_{fill}$ could be explored, such as power-law formations, or a derivation from the microstructure of the book. Allowing variable trade quantities, partial fills, and queue-length effects would bring the model closer to real market microstructure, and may modify the separation of timescales between price and wealth equilibration that we observed. Agents could be allowed to make over-the-counter trades as well as using an order-book exchange; probably this would lead to stronger convergence to equilibrium.

More broadly, our results suggest that the thermodynamic structure of thermal macroeconomics is a robust feature of macroscopic exchange, surviving the transition to a setting that does not satisfy the framework's microscopic assumptions, while the dynamic predictions are more sensitive to the type of exchange. The order-book therefore appears not as a counterexample to thermal macroeconomics, but as evidence of the framework's ability to extend beyond the idealised settings in which it was first formulated.

\section{Data Availability}

The code for the simulations in this paper is available at \cite{Padigala}.

\section*{Acknowledgements}
We are grateful to Nick Chater for comments.

\appendix

\section{Appendix: Financial contact between two books with same \textit{M}, different \textit{G}}
\label{sec:appendixA}

Consider the four actions that agents consider in this setting.

\paragraph{1. A agent bids in book B.}
The A principal pays the book-B price, while the B affiliate gains one unit of goods:
\[
\Delta \log U_{A\text{ bid in }B}
=
(\eta_A-1)\log\left(1-\frac{p_B}{m_A}\right)
+
(\alpha_B-1)\log\left(1+\frac{1}{g_B}\right).
\]
Therefore,
\[
\Delta \log U_{A\text{ bid in }B}
\approx
-(\eta_A-1)\frac{p_B}{m_A}
+
(\alpha_B-1)\frac{1}{g_B}.
\]
We will consider the effect of actions at the indifference price. Substituting $p_{B, indiff}$ for $p_B$:
\[
p_{B,indiff}
=
\frac{\alpha_B-1}{\eta_B-1}\frac{m_B}{g_B},
\]
gives
\[
\Delta \log U_{A\text{ bid in }B}
\approx
\frac{\alpha_B-1}{g_B}
\left[
1
-
\frac{\eta_A-1}{\eta_B-1}
\cdot\frac{m_B}{m_A}
\right].
\]
Since \(m_A=m_B\) in this setting,
\[
\Delta \log U_{A\text{ bid in }B}
\approx
\frac{\alpha_B-1}{g_B}
\left[
1
-
\frac{\eta_A-1}{\eta_B-1}
\right].
\]

\paragraph{2. A agent asks in book B.}
The A principal receives the book-B price, while the B affiliate loses one unit of goods:
\[
\Delta \log U_{A\text{ ask in }B}
=
(\eta_A-1)\log\left(1+\frac{p_{B}}{m_A}\right)
+
(\alpha_B-1)\log\left(1-\frac{1}{g_B}\right).
\]
Thus,
\[
\Delta \log U_{A\text{ ask in }B}
\approx
(\eta_A-1)\frac{p_{B,indiff}}{m_A}
-
(\alpha_B-1)\frac{1}{g_B}.
\]
Substituting for \(p_{B,indiff}\) gives
\[
\Delta \log U_{A\text{ ask in }B}
\approx
\frac{\alpha_B-1}{g_B}
\left[
\frac{\eta_A-1}{\eta_B-1}
-
1
\right].
\]

\paragraph{3. B agent bids in book A.}
Following the logic of an agent from Economy A posting a bid in Economy B, we can obtain,
\[
\Delta \log U_{B\text{ bid in }A}
\approx
\frac{\alpha_A-1}{g_A}
\left[
1
-
\frac{\eta_B-1}{\eta_A-1}
\right].
\]

\paragraph{4. B agent asks in book A.}
Following the logic of an agent from Economy A posting an ask in Economy B, we can obtain,
\[
\Delta \log U_{B\text{ ask in }A}
\approx
\frac{\alpha_A-1}{g_A}
\left[
\frac{\eta_B-1}{\eta_A-1}
-
1
\right].
\]

In the case that the principal-affiliate pairings have identical preferences, $\eta_A = \eta_B$ and $\alpha_A = \alpha_B$, the ratio of their money exponents reduces to unity. All four joint utility increments above vanish identically at the indifference price, and no systematic monetary flow is predicted.

Let us analyse the dynamics for populations with independently drawn exponents. The two trades that move money $B \to A$, namely ``A asks in B'' and ``B bids in A'', are favoured precisely when $(\eta_A-1)/(\eta_B-1) > 1$, as the changes in utilities for these actions are positive in this regime. Conversely, the trades moving money $A \to B$ are favoured when $(\eta_A-1)/(\eta_B-1) < 1$.  Agent A's contribution to the directional bias is governed by $\mathbb{E}\left[1 - \frac{\eta_A-1}{\eta_B-1}\right]$, and Agent B's in the same direction by $\mathbb{E}\left[\frac{\eta_B-1}{\eta_A-1}-1\right]$. Since $\eta_A, \eta_B$ are identically distributed, these biases are equal in magnitude and opposite in direction. Therefore, across realisations in simulations, no consistent direction of flow is observed. 

\bibliographystyle{plain}

\end{document}